\documentclass[fleqn,usenatbib]{mnras}

\usepackage{newtxtext,newtxmath}
\usepackage[normalem]{ulem}
\usepackage[T1]{fontenc}

\DeclareRobustCommand{\VAN}[3]{#2}
\let\VANthebibliography\thebibliography
\def\thebibliography{\DeclareRobustCommand{\VAN}[3]{##3}\VANthebibliography}

\usepackage{graphicx}	
\usepackage{amsmath}	
\usepackage{threeparttable}
\usepackage{color}
\usepackage{ae,aecompl}
\usepackage{rotating}
\usepackage{booktabs}
\usepackage{siunitx}
\usepackage{adjustbox}

\usepackage{amssymb}	
\usepackage{rotating}
\usepackage{pdflscape}
\usepackage{comment}
\usepackage{xcolor}

\makeatletter
\AtBeginDocument{%
  \let\orignatlinkstart\hyper@natlinkstart
  \let\orignatlinkend\hyper@natlinkend
  \renewcommand*\hyper@natlinkstart[1]{\leavevmode\hbox\bgroup\orignatlinkstart{#1}}%
  \renewcommand*\hyper@natlinkend{\orignatlinkend\egroup}%
}
\makeatother

\title[Proto-brown dwarfs in $\rho$ Oph]{Born to run: early-stage proto-brown dwarfs in $\rho$ Oph}

\author[Riaz et al.]{
B. Riaz,$^{1}$\thanks{E-mail: basriaz@gmail.com}
Simon P. Goodwin,$^{2}$
D. Stamatellos$^{3}$
\\
$^{1}$I. Physikalisches Institut der Universit\"{a}t zu K\"{o}ln, Zuelpicher Str. 77, D-50937 K\"{o}ln, Germany \\
$^{2}$Astrophysics Research Cluster, School of Mathematical \& Physical Sciences, University of Sheffield, Sheffield, S3 7RH, UK\\
$^{3}$ Jeremiah Horrocks Institute for Mathematics, Physics and Astronomy, University of Lancashire, PR5 2HE, Preston, UK
}

\date{Accepted XXX. Received YYY; in original form ZZZ}

\pubyear{\the\year{}}

\begin{document}
\label{firstpage}
\pagerange{\pageref{firstpage}--\pageref{lastpage}}
\maketitle

\begin{abstract}

We present a near-infrared spectro-imaging survey using ERIS/SPIFFIER at the Very Large Telescope of nine young, faint Class 0/I brown dwarf and planetary-mass objects in the $\rho$ Ophiuchi Cloud Complex. The targets span Lynds Dark Nebulae with different gas densities, cloud structures, and star-formation activity, enabling an initial assessment of environmental effects on sub-stellar formation and early evolution. All targets show signatures of youth as evidenced by H$_{2}$ molecular outflows, [Fe~II] atomic jets, strong accretion and outflow activity, and high jet efficiencies. A strong negative correlation is found between the jet efficiencies and the bolometric luminosities among proto-brown dwarfs but is completely absent in the low-mass protostars. We identify the first simultaneous observation of a collimated, high-velocity jet overlapped on a wide-angle, low-velocity outflow, towards a proto-brown dwarf. The strong asymmetry of both components suggests the presence of a warped disc. Comparing the accretion properties of proto-brown dwarfs with protostars shows a relatively flat accretion-rate-luminosity relation, which supports a formation scenario via disc fragmentation. A notable case is ISO-Oph 150 that exhibits physical properties consistent with the disc fragmentation model. Objects located near relatively massive B/Be stars show spectra dominated by ionized lines, with ionized emission much stronger than standard jet/outflow and accretion diagnostics. These are probably cases of externally heated dense proto-brown dwarf cores that may have formed via photo-erosion. Our results highlight the importance of combining spectro-imaging diagnostics with competing formation scenarios to constrain the origin of sub-stellar and isolated planetary-mass objects.

\end{abstract}


\section{Introduction}

Proto-brown dwarfs have been studied from several directions, including physical structure, accretion and outflow activity, and chemistry. Multi-wavelength surveys have identified and characterised proto-brown dwarf candidates in $\sigma$~Orionis, Serpens, Ophiuchus, and Perseus \citep{riaz+15, riaz+16, riaz+18, riaz+19a}. Deep narrow-band imaging in $\sigma$~Orionis led to the discovery of HH~1165, the first large-scale Herbig--Haro jet driven by a proto-brown dwarf \citep{riaz+17}. Near-infrared spectroscopy shows that proto-brown dwarfs have accretion and mass-loss rates and jet efficiencies comparable to low-mass protostars \citep{riaz+bally21}. ALMA observations have revealed a large-scale ($\sim$2000 au) spiral and streamer feeding a candidate proto-brown dwarf, a pseudo-disc, complex outflow and envelope structures, and probed the inner disc region with HCN \citep{riaz+19b, riaz+24, riaz+24b, riaz+machida21}. Single-dish surveys have found depletion of CO and enhanced CN/HCN and HNC/HCN ratios \citep{riaz+18, riaz+19a}. They have also shown enhanced deuterium fractionation, with the first detections of CH$_{3}$D and D$_{2}$CO in proto-brown dwarfs \citep{riaz+thi22a, riaz+thi22b, riaz+thi22c}, and warm and cold methanol components that indicate warm corinos \citep{riaz+23}. The presence of a warm corino is also indicated by the ALMA detection of c-C$_{3}$H$_{2}$ close to a candidate proto-brown dwarf \citep{riaz+24}. Modelling of the pseudo-disc has shown that its structure is consistent with core collapse simulations of brown dwarf formation, as a scaled-down version of low-mass star formation \citep{riaz+19b}, while the spiral and streamer can be explained by either a pseudo-disc twisted by core rotation or the collision of dense very low-mass cores \citep{riaz+24}.

Studying brown dwarf formation in different environments helps understand the multiple processes through which they might form.  There have been several formation theories proposed for brown dwarfs including various ways of forming them directly in clouds \citep[e.g.][]{bate09,bate12,mathew+federrath21,hennebelle+grudic24,riaz+24}, various ways of ejecting and liberating them from young multiple-star systems before they can gain significant mass \citep[e.g.][]{reipurth+clarke01,goodwin+04,goodwin+whitworth07,reipurth+mikkola15,drass+16}, fragmentation of massive circumstellar discs \citep[e.g.][]{stam+07,stamatellos+whitworth09}, formation by photo-erosion of pre-stellar cores \citep[e.g.][]{whitworth+zinnecker04}. Observations of the youngest brown dwarfs in diverse environments can provide critical benchmarks for testing these theories \citep[e.g.][]{drass+16,riaz+24}.  

Owing to its proximity, youth, and diversity of star-forming environments, the $\rho$ Ophiuchi Cloud Complex ($\rho$ Oph) provides an excellent laboratory for investigating the earliest stages of brown dwarf formation. This complex spans an area of \(4.5^{\circ} \times 6.5^{\circ}\) on the celestial sphere. At a distance of 140$\pm$10 pc \citep{ortiz-leon17}, it is one of the nearest, youngest ($\leq$2 Myr), and most active star-forming reservoir in the solar neighbourhood \citep[for details of $\rho$ Oph see][and references therein]{wilking+08}.  We have conducted a spectro-imaging survey of nine early-stage proto-brown dwarf candidates distributed across the different Lynds Dark Nebulae \citep[LDN;][]{lynds62} within $\rho$ Oph, we note that the total sample of early-stage proto-brown dwarf candidates is much larger, we selected a subset.

The current census of the $\rho$ Oph cloud complex comprises 373 confirmed young stellar members, based on Gaia astrometry, infrared photometry, and spectroscopic confirmation \citep{evans+09,esplin+luhman20}. The luminosities of these YSOs range between $\sim 0.003-40 L_{\sun}$. About 48\% of these YSOs have luminosities below 0.1 $L_{\sun}$ and are potentially substellar objects. Among the combined ``embedded'' sources (Class 0/I objects), there are 47 YSOs with luminosities below 0.1 $L_{\sun}$, and 32 at $>0.1 L_{\sun}$, indicating a potential proto-brown dwarf/protostar ratio of $\sim$1.5. The most luminous protostar is 18 $L_{\sun}$ and the least luminous proto-brown dwarf candidate is 0.001 $L_{\sun}$. The overall YSO census suggests an excess of substellar candidates, at least during the early evolutionary stages. However, these surveys are still incomplete due to high extinction and low sensitivity at the substellar/planetary mass end. 

The initial mass function (IMF) in the $\rho$ Oph cloud complex is broadly consistent with the canonical IMF observed in other nearby star-forming regions; spectroscopic and photometric surveys find that the mass distribution rises from solar masses toward lower masses, peaks around $\sim$0.2-0.3 $M_{\sun}$, and then declines into the brown dwarf regime \citep[e.g.][]{comeron+93, williams+95, bontemps+01, demarchi+10, erickson+11, alvesdo+13}. 

There are several LDN integrated into the broader structure of the $\rho$ Oph. The two main dense star-forming zones are LDN 1688 and LDN 1689. They host a high concentration of dense gas clumps (e.g., Oph-A through Oph-F) and an embedded cluster of hundreds of newborn stars, including the famous VLA 1623 protostellar system. A distinct filamentary hub is located in LDN 1689 that feeds into the complex's long dust streamers. LDN 1689 is known for its rich population of solar-type low-mass protostars, most notably the deeply embedded IRAS 16293-2422 protostellar system.

The massive, western portion of the cloud complex contains LDN 1681, nestled right on the southern edge of the main star cluster matrix; LDN 1686, a compact, high-opacity dust wedge cutting through the glowing blue reflection nebula IC 4604; LDN 1680 marks the dense, star-forming western periphery, and the LDN 1712 to LDN 1729 eastern streamers, a long, connected chain of dark dust lanes that map out the famous ``Dark River'' filament system.

Our selected targets span LDNs that differ in gas density, cloud structure, and level of star formation activity, enabling an initial assessment of how local environmental conditions may influence the formation and early evolution of sub-stellar objects. Such observations are particularly valuable because the youngest proto-brown dwarfs retain signatures of their formation processes, allowing direct comparison with theoretical models. By sampling proto-brown dwarf candidates across multiple environments within the same molecular cloud complex, this pilot survey minimises uncertainties associated with age, distance, and large-scale cloud properties while isolating the effects of local conditions. The results therefore provide an important first step toward testing whether brown dwarf formation proceeds through a universal mechanism or is shaped by environmental factors, with broader implications for understanding the origin of the substellar population and the low-mass end of the initial mass function.

Section~\ref{targets} explains the characteristics and locations of the targets. Our VLT/ERIS observations, the data analysis and the results are explained in Sections~\ref{obs} and \ref{analysis}. A discussion on the results and possible brown dwarf formation scenarios is presented in Section~\ref{discussion}.

\section{Sample}
\label{targets}

The targets were selected based on their near-infrared colours, evolutionary stage, bolometric luminosity, and the location in $\rho$ Oph. 

\subsection{Fundamental Properties}

\begin{table*}
\centering
\caption{Sample}
\label{sample}
\begin{threeparttable}
\begin{tabular}{lllllllll} 
\hline
SSTc2d Designation & Alternate Names/MHO Number & $L_{\rm bol}$ ($L_{\sun}$)\tnote{a} & JHK$_{s}$ [mag]\tnote{b}	 \\
\hline
J162730.9-242733  & ISO-Oph 150; Oph L1688 28  & 0.04 & J=18.04, H=16.75, K$_{s}$=14.86	\\
J162145.1-234232  & MHO 2157 & 0.065  & J=16.25, H=14.71, K$_{s}$=13.57	\\
J164526.7-240305   &  -- &  0.013 & J=17.06, H=16.04, K=14.75 \\
J162857.9-244055	& MHO 2158, Oph-emb 18  &  0.06  & J=18.19, H=15.79, K=13.87 	\\
J162748.2-244225    & -- & 0.04 & J=18.65, H=16.37, K=14.42  \\
J162625.5-242301    & MHO 2137, Oph-emb 9, Oph L1688 5  &  0.14  & J=16.48, H=15.29, K=13.34 	\\
J162640.5-242714    &  ISO-Oph 54, Oph-emb 22, Oph L1688 10  &  0.15  &  J=17.83, H=15.71, K=12.34  \\
J163152.0-245726	&  ISO-Oph 202, Oph-emb 7 &  0.02   & J= 18.16, H=16.33, K=15.30  \\
J162138.7-225328    &  --  & 0.015  &  J=17.01, H=15.87, K=15.11 	\\
\hline
\end{tabular}
\begin{tablenotes}
\item[a] Errors on $L_{\rm bol}$ are estimated to be 20-40 per cent. 
\item[b] Near-infrared photometry from the 2MASS/UKIDSS databases. 
\end{tablenotes}
\end{threeparttable}
\end{table*}

\begin{figure}
  \centering              
     \includegraphics[width=3.5in]{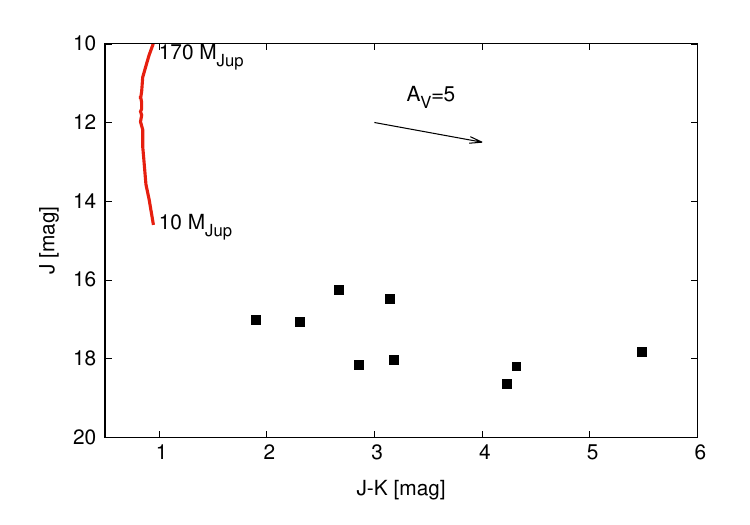}
     \caption{The near-infrared color-magnitude diagram for the targets (black points). Red line is the 0.5 Myr isochrone from \citet{baraffe+15} pre-main sequence evolutionary models, with the masses labelled at the end points of the track. The reddening vector for A$_{V}$ = 5 mag is plotted. }
     \label{NIR-cmd}
  \end{figure}

Figure~\ref{NIR-cmd} shows the near-infrared color-magnitude diagram for the targets. The source extinction is 8-10 mag \citep[e.g.][]{evans+09}. Overplotted is the 0.5 Myr isochrone with the mass range from \citet{baraffe+15} pre-main sequence evolutionary models. These models do not provide isochrones younger than 0.5 Myr. All of our targets have {\it much} redder colors, with (J-K)$\geq$2, and are much fainter by $\sim$2-6 magnitude compared to the 0.5 Myr isochrone. This suggests that these have masses much lower than 10 $M_{\rm Jup}$ and ages much younger than 0.5 Myr. 

The sample is listed in Table~\ref{sample}. All of the targets are in the Class 0/I stage of evolution, based on the extinction-corrected 2-24 $\micron$ spectral slope of the spectral energy distribution (SED). These objects also satisfy the Stage 0/I criteria described in \citet{riaz+18}. Given their early evolutionary stages, these objects are expected to be younger than $\sim$0.1 Myr, as also shown through modelling of ALMA molecular line observations of similarly young proto-brown dwarfs \citep[e.g.][]{riaz+19b,riaz+machida21}. The extinction-corrected bolometric luminosity, $L_{\textrm{bol}}$, for the targets is in the range of $\sim$0.01--0.15 $L_{\sun}$, as measured by integrating the observed infrared to sub-mm/mm SEDs. 

The (cold) dust masses for our targets have been previously measured in millimeter continuum observations and are reported to be in the range of $\sim$0.4-19 $M_{\rm Earth}$ \citep[][]{cieza+19,encalada+21}; three targets (J162138.7, ISO-Oph 150, J164526.7) are undetected in the millimeter continuum and have an upper limit on their dust mass of $<$0.1 $M_{\rm Earth}$ \citep[][]{cieza+19}. Assuming a gas to dust mass ratio of 100, this would imply a total (dust+gas) mass of $\leq$6 $M_{\rm Jup}$. 

We can set further constraints on the total (dust+gas) mass of the central object using the $L_{\rm int}-M_{\rm obj}$ tracks for Class 0/I objects from \citet{vorobyov+17}, where the internal luminosity $L_{\rm int}$ is estimated to be $\sim$70-80 per cent of $L_{\rm bol}$ \citep[e.g.][]{riaz+16}. The upper limit using the `cold' tracks at 0.5 Myr is $<$0.01 $M_{\sun}$ for the targets. These objects are expected to be much younger than 0.5 Myr, based on the modelling-based age estimates for a few proto-brown dwarfs \citep{riaz+19b}. Thus, in the present epoch, these objects are either sub-stellar or isolated planetary mass candidates in their early Class 0/I stage of evolution. 

\subsection{Location}  

Section~\ref{maps} in the appendix shows the large-scale maps in the {\it Spitzer} 24 $\micron$ band for the targets. We provide here a brief summary on the location of each object.

\begin{itemize}

\item 
{\bf ISO-Oph 150} is located near the eastern edge of LDN 1688 in a region of high dust extinction (Fig.~\ref{targ9-1}). It lies at about 30,000 au from the bright B5-F2 T Tauri star, ISO-Oph 159, and at a similar distance from the 2.6 $L_{\sun}$ protostar, ISO-Oph 134. The immediate surroundings of this target can be seen in Fig.~\ref{targ9-2}. It lies at a projected distance of about 2,000 au from the solar-type (1-3 $L_{\sun}$) protostar, ISO-Oph 147, and $\sim$5,000 au from the K6.5 star ISO-Oph 144. 

\item
{\bf J162145.1} is located about 34,000 au from the edge of the dark nebula LDN 1680 (Fig.~\ref{pBD7}). This LDN sits on the western, lower-density periphery of the broader $\rho$ Oph star-forming region. It does not possess an internal, highly evolved cluster of ionizing stars. In the close vicinity of J162145.1, there is the B6.5 star HD 147196 and the M7 giant Elias 2-3 towards the west (Fig.~\ref{pBD7}), and the M5.5 star 2MASS J16214848-2340273 just north of it. 

\item
{\bf J164526.7} lies near the eastern edge of LDN 1729 (Fig.~\ref{targ11}). This nebula maps out a portion of $\rho$ Oph streamers and forms a long dust pipeline stretching across a roughly 4 to 5 degrees region. It is a low-density, diffuse environment that lacks the dense, highly concentrated star-forming clumps found in the western hubs. Other than the B5 emission line star CD-23 12904, there are no known massive stars in this region; the other labelled stars in Fig.~\ref{targ11} are M dwarfs and long-period binaries. 

\item 
{\bf Oph-emb 18} is located in an uncrowded, low-density, diffuse environment within LDN 1688 and the northern sub-cloud component, LDN 1689N (Fig.~\ref{targ3}). The closest stars to Oph-emb 18 are the M1 giant VSS II-38 and the M2 dwarf WSB 63. 

\item 
{\bf J162748.2} is located within LDN 1681 and is surrounded by multiple massive stars: J162727.99-243933.4, a 27 $L_{\sun}$ protostar;  Oph-emb 16, a 41 $L_{\sun}$ Class I object; WL 16, a A0-F3 star; WL 20, an M0 T Tauri star; WL 22, a 2.7 $L_{\sun}$ protostar; and SR 24A, a K1 emission line star. J162748.2 forms a part of a trail of smaller, fainter YSOs seen southward of these massive stars (Fig.~\ref{targ3}).

\item
{\bf Oph-emb 9} and {\bf Oph-emb 22} are both located in LDN 1688 (Fig.~\ref{targs4-5}), the highly active, star-forming central core of the $\rho$ Oph that hosts a dense embedded cluster containing over 300 young embedded objects, T Tauri variables, low-mass stars, and brown dwarfs. Oph-emb 9 sits inside the highly compact, heavily obscured Oph-A core clump. Oph-emb 22 resides within the southern finger of the dense Oph-A/Oph-C core overlap region of LDN 1688. 

Oph-emb 9 is irradiated by massive stars in its surroundings (Fig.~\ref{targs4-5}), most notably, the $\sim$1000-1600 $L_{\sun}$ Herbig Be star, GSS 35, and the 14 L$_{\sun}$ protostar, GSS 30, located just $\sim$1$\arcmin$ ($\sim$8400 au) towards the east and the west, respectively. Further west are the Herbig-Haro object HH 312 ($\sim$2 $L_{\sun}$) and the K0 type star, Haro 1-6, while to the north and south are the early-to-mid K-type stars GSS 31 and GSS 32 (Fig.~\ref{targs4-5}). In contrast, the immediate surroundings of Oph-emb 22 are relatively less crowded, with no massive stars within $\sim$30,000 au of the source. 

\item
{\bf Oph-emb 7} is located near the edge of LDN 1689 (Fig.~\ref{targ1}). This object is categorized as an externally heated dense core as it resides near the periphery of the cloud. There are three bright stars at $\sim$1$\arcmin$-3$\arcmin$ ($\sim$8,400-25,000 au) north of Oph-emb 7: ISO Oph 204, a $\sim$5 $L_{\sun}$ T Tauri star; ISO-Oph 209, a $\sim$8 L$_{\sun}$ protostar; and ISO-Oph 200, a $\sim$1 $L_{\sun}$ Flat-spectrum source (Fig.~\ref{targ1}). 

\item
The location of {\bf J162138.7} is most consistent with the more diffuse cloud structures around LDN 1681/LDN 1682 in the western part of the $\rho$ Oph dark cloud complex (Fig.~\ref{targ6}). It is not located in any of the dense LDN or an externally irradiated regions. The nearest object to J162138.7 is WD+M5 radio-pulsating white dwarf eclipsing binary, AR Sco, located about 16,800 au away. Towards its west is a M5 dwarf J16211848, and towards the south is a K7-M1 star J16213192 (Fig.~\ref{targ6}).

\end{itemize}

\section{Observations and Data Reduction}
\label{obs}

Data were obtained using the integral field spectrograph ERIS-SPIFFER at the ESO Very Large Telescope (VLT) in 2025 (programme ID 115.284G and 115.284J; PI: B. Riaz). We used the H and K gratings for all targets and J for two targets at low-resolution ($\sim$5000-5600). The spatial scale was 250 mas with a field of view on the sky of 8$\arcsec$$\times$8$\arcsec$. Observations were taken in the noAO mode for 7 targets and in the NGS mode for 2 targets. The standard object-sky ABB$^{\prime}$A$^{\prime}$ mode was used. The exposure times were $\sim$1-2 hours per target. The seeing was 0.7$\arcsec$ -- 0.8$\arcsec$ in all observations. The ERIS data reduction pipeline was used to obtain the flux-calibrated data. The telluric standards of Hip026694, Hip081214, Hip089384, Hip088201, and Hip098641 were used to apply telluric correction and remove the atmospheric transmission features. To inter-calibrate the fluxes for the three J, H, K spectral segments, we normalized the spectra to the 2MASS or UKIDSS photometry (Table~\ref{sample}). 

\section{Data Analysis and Results}
\label{analysis}

We used the same methods as described in detail in \citet{riaz+bally21} to measure the extinction in the jet, the continuum-subtracted line intensities, the line center velocities, the accretion and outflow activity rates, and for building the continuum-subtracted spectro-images. 

\subsection{Spectra}

Section~\ref{spectra} in the appendix shows the near-infrared spectra for the targets. The typical diagnostics of H$_{2}$ and [Fe~II] of jet/outflow activity and Brackett $\gamma$, upper Brackett, and Paschen $\beta$ lines of accretion activity are detected towards all targets at a range in intensities. The line center velocities and integrated fluxes for the brightest H$_{2}$ and [Fe~II] lines and the Brackett $\gamma$ and Paschen $\beta$ lines detected towards the targets are listed in Tables~\ref{out-lines} and ~\ref{acc-lines} in Appendix B. We have used the standard non-relativistic formula to calculate the Doppler shifts, with the sign convention of negative (blue-shifted, approaching gas) and positive (red-shifted, receding gas). The line velocity shifts range from $\sim$11 -- 940 km s$^{-1}$. Most targets show red-shifted emission in the [Fe~II] and the Brackett $\gamma$ lines. The [Fe~II] jet velocities are typically higher than the H$_{2}$ outflow velocities. 

\begin{itemize}

\item {\bf J-band spectra} \\
The J-band spectra are only observed for J162145.1 and J164526.7. J162145.1 shows a strong H$_{2}$ emission line at $\sim$1.186 $\micron$ and comparatively weaker emission in the [Fe~II]$\lambda$1.25 $\micron$ line and Pa$\beta$ (Fig.~\ref{spec-pBD7}). In contrast, J164526.7 shows an unusually broad [Fe~II]$\lambda$1.25 $\micron$ line (Fig.~\ref{spec-targ11}) and much weaker emission in H$_{2}$. 

\vspace{0.1in}

\item {\bf H-band spectra} \\
The H-band spectra for Oph-emb 9 (Fig.~\ref{spec-targ5}), Oph-emb 22 (Fig.~\ref{spec-targ4}), Oph-emb 7 (Fig.~\ref{spec-targ1}), ISO-Oph 150 (Fig.~\ref{spec-targ9}), and J162748.2 (Fig.~\ref{spec-targ10}) are dominated by several ionized lines, most notably, the Fe~I lines. In addition, there is emission in the upper Brackett lines from Br 10 to Br 19. ISO-Oph 150 shows a notably strong Br 12 line at $\sim$1.6412 $\micron$ (Fig.~\ref{spec-targ9}). Also notable is the strong [Fe~II] emission line at $\sim$1.644 $\micron$ in the H-band spectrum for J162145.1 (Fig.~\ref{spec-pBD7}).

\vspace{0.1in}

\item {\bf K-band spectra} \\
The K-band spectra for ISO-Oph 150 (Fig.~\ref{spec-targ9}) and Oph-emb 7 (Fig.~\ref{spec-targ1}) are notable for showing stronger emission in various ionized species, such as, Fe~I, Si~I, S~II, O~II, Zn~I, He~I, compared to the [Fe~II] or H$_{2}$ lines. The K-band spectrum for J162145.1 (Fig.~\ref{spec-pBD7}) is totally dominated by H$_{2}$ lines, indicating the presence of a strong molecular outflow, while J164526.7 (Fig.~\ref{spec-targ11}) shows an unusually strong and broad Br$\gamma$ line profile, indicating strong accretion activity. J162138.7 is the only object that shows strong emission in the H$_{2}$ 1.957 $\micron$ line (Fig.~\ref{spec-targ6}). 

\end{itemize}

An evolutionary trend in the jets from a molecular to an ionic composition is expected due to changes in the density of the jet and the ambient medium where the jet propagates \citep[e.g.][]{riaz+bally21}. In this respect, J162145.1 is in the Class 0 while J164526.7 is in the Class I stage. The spectra for the remaining objects while being dominated by several ionized lines show similar strengths in the H$_{2}$ and [Fe~II] lines, and could be in transition from the Class 0 to Class I stage. 

The Paschen and Brackett hydrogen recombination lines likely originate from shocks associated with magnetospheric accretion. The Br$\gamma$ line has a critical density of $>10^{10}$ cm$^{-3}$ and originates from the inner, more ionized disc regions where Keplerian velocities are high. Emission in the upper Brackett lines is associated with the same high-excitation regions as observed in Br$\gamma$, namely the inner regions of the accretion disc, magnetospheric accretion flows, and/or the first few au of the jet \citep{riaz+bally21}.

If the gas excitation conditions at the base of the jet are modest, then such conditions will be favourable for H$_{2}$ emission but not [Fe~II]. The absence of [Fe~II] but presence of H$_{2}$ line detection indicates that the jet has low-excitation conditions or it is composed mostly of molecular material. The presence of both [Fe~II] and H$_{2}$ lines suggests that if [Fe~II] traces the collimated high-velocity jet, then the momentum in this jet is sufficient to drive, entrain, and accelerate the molecular outflow traced by H$_{2}$ \citep{riaz+bally21}.

\subsection{Activity Rates}

Section~\ref{spectra} in the appendix lists the data tables for the line intensities and velocities in these diagnostics for the targets. We used the methods described in \citet{riaz+bally21} to measure the accretion and outflow activity rates and the jet efficiencies ($\dot{M}_{\rm out}$/$\dot{M}_{\rm acc}$) listed in Table~\ref{rates}. The jet extinction is 15-20 mag for the targets, as measured using the different methods described in \citet{riaz+bally21}. The mass accretion rate, $\dot{M}_{\rm acc}$, was derived using the Pa $\beta$ and Br $\gamma$ lines, while the mass outflow rate was derived using the brightest [Fe~II] and H$_{2}$ lines detected towards the targets. For the jet efficiencies, we used the average value of $\dot{M}_{\rm out}$ derived using the [FeII] and H$_{2}$ lines, and $\dot{M}_{\rm acc}$ derived using the Br$\gamma$ line. 

The outflow rate derived using the [Fe~II] line is 1-2 orders of magnitude higher than that derived using the H$_{2}$ line. This suggests that [Fe~II] traces a large fraction of the total outflow mass. The accretion rate is of the same order using the Pa $\beta$ and Br $\gamma$ lines (Table~\ref{rates}). Overall, the activity rates for the targets are of the order of 10$^{-6}$--10$^{-9}$ M$_{\sun}$ yr$^{-1}$, within the range typically observed in Class 0/I YSOs \citep[e.g.][and references therein]{riaz+bally21}. An exception is J162138.7 with activity rates of $<$10$^{-9}$ M$_{\sun}$ yr$^{-1}$; line-of-sight effects could result in a weaker activity level than expected during the main accretion phase of the Class 0/I evolutionary stage. 

The uncertainties in the activity rates are due to the range in the extinction estimated using different methods, the stellar parameters that are derived using the evolutionary models, the error on flux measurements due to the uncertainty in defining the pseudo-continuum, as well as the measurement uncertainty on the velocity and jet parameters \citep{riaz+bally21}. From propagating these errors, we estimate a 20-40 per cent uncertainty on the derived values for the activity rates.

\begin{table*}
\centering
\caption{Activity Rates and Jet Efficiencies}
\label{rates}
\begin{tabular}{l|c|c|c|c|c} 
\hline
Object	&	\multicolumn{2}{c}{$\dot{M}_{\rm acc}$ [M$_{\sun}$ yr$^{-1}$]} 	&   \multicolumn{2}{c}{$\dot{M}_{\rm out}$ [M$_{\sun}$ yr$^{-1}$]} 	&   Jet efficiency ($\dot{M}_{\rm out}$/$\dot{M}_{\rm acc}$)\tnote{a}			\\	\hline
		&     		Br$\gamma$	&	Pa$\beta$  	&  	[Fe~II]		&  H$_{2}$  	&	\\		
\hline
ISO-Oph 150	& 	1.5 $\times 10^{-8}$	&	--	&	2.1$\times 10^{-8}$		&	4.4$\times 10^{-9}$	& 0.8	\\
J162145.1		&	1.9 $\times 10^{-7}$	&	2.0$\times 10^{-7}$		&	8.5$\times 10^{-8}$		&	5.0$\times 10^{-10}$	&  0.2	\\
J164526.7		&	5.7$\times 10^{-7}$		&	1.5$\times 10^{-7}$		&	6.6$\times 10^{-7}$		&	1.7$\times 10^{-9}$		&  0.6  \\
Oph-emb 18	&	4.6$\times 10^{-8}$		&	--	&	6.4$\times 10^{-9}$		&	7.3$\times 10^{-10}$	 & 0.1	\\
J162748.2		&	1.4$\times 10^{-7}$		&	--	&	9.4$\times 10^{-8}$		&	1.1$\times 10^{-9}$	&  0.3  \\
Oph-emb 9	&	3.6$\times 10^{-7}$		&	--	&	8.9$\times 10^{-8}$		&	5.9$\times 10^{-9}$	& 0.1	\\
Oph-emb 22 	&	1.0$\times 10^{-6}$		&	--	&	1.2$\times 10^{-7}$		&	1.3$\times 10^{-8}$	& 0.1	\\
Oph-emb 7	&	7.5$\times 10^{-9}$		&	--	&	1.3$\times 10^{-7}$		&	9.3$\times 10^{-9}$	& 9.1	\\
J162138.7		&	1.8$\times 10^{-12}$	&	--	&	1.5$\times 10^{-11}$	&	2.3$\times 10^{-11}$	 & 10.6	\\
\hline
\end{tabular}
\begin{tablenotes}
\item[a] The jet efficiency ($\dot{M}_{\rm out}$/$\dot{M}_{\rm acc}$). Here, we used the average value of $\dot{M}_{\rm out}$ derived using the [FeII] and H$_{2}$ lines, and $\dot{M}_{\rm acc}$ derived using the Br$\gamma$ line. 
\end{tablenotes}
\end{table*}

\subsection{Spectro-images}
\label{spectro}

We present here a discussion on the spectro-images where some form of elongated structure is seen. The remaining line images show a compact structure centered on the source. 

\subsubsection{One-sided Jet and Outflow driven by J162145.1}

 \begin{figure*}
  \centering              
     \includegraphics[width=4in]{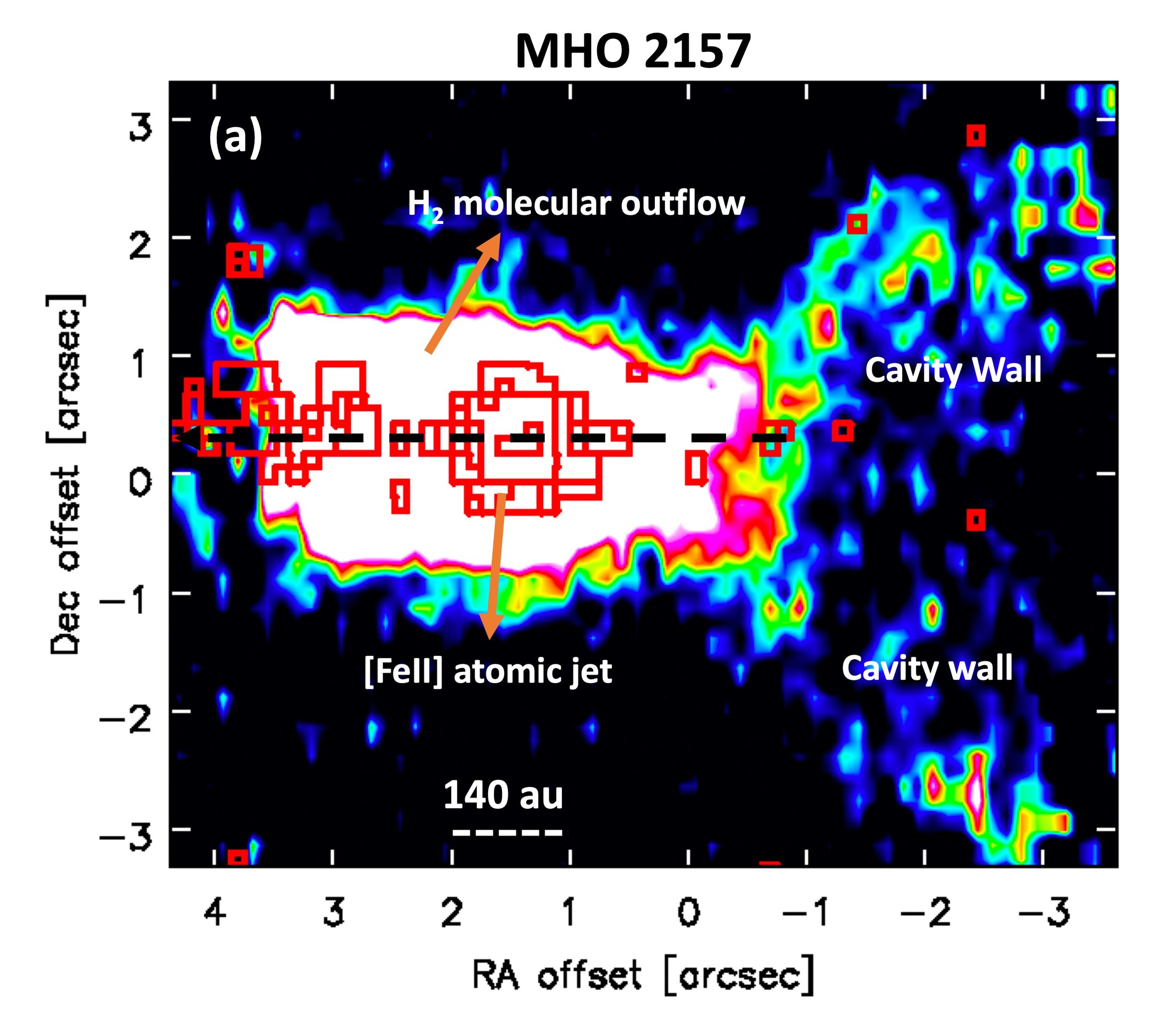}	\\
     \includegraphics[width=5in]{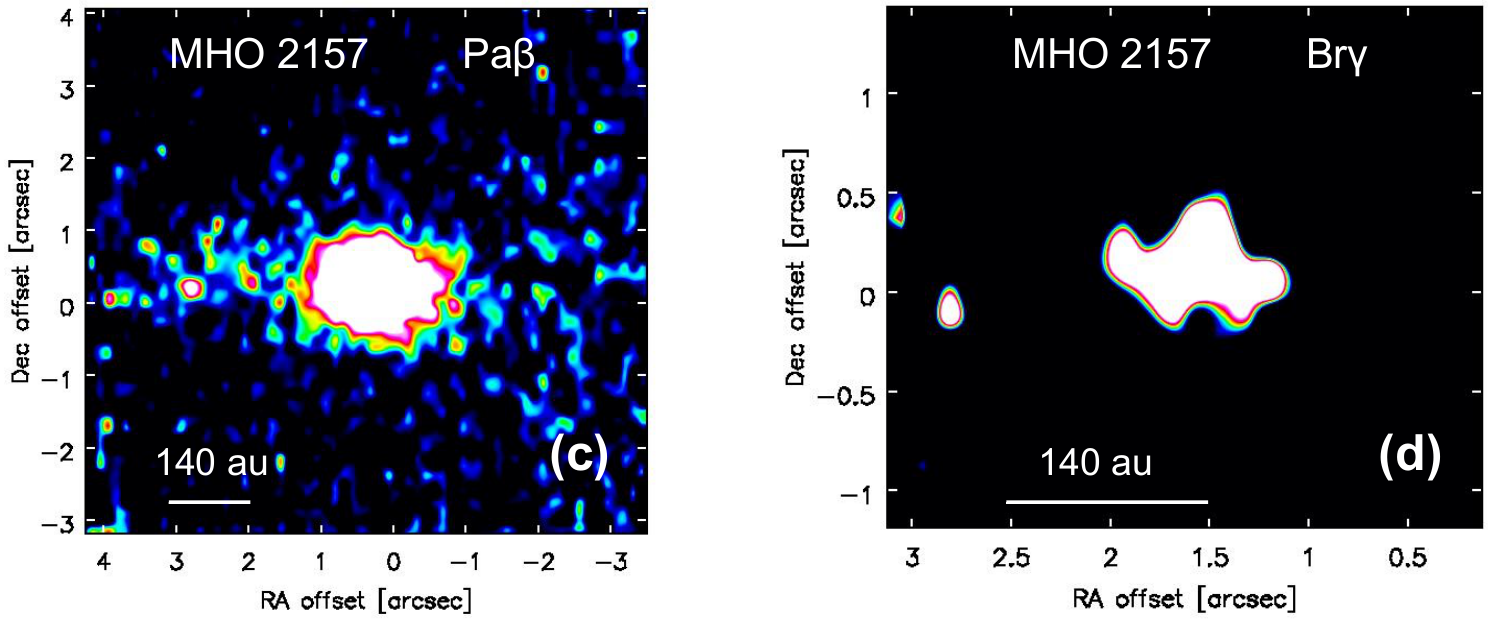}     
     \caption{The continuum-subtracted integrated intensity maps (moment 0 maps) in the H$_{2}$, [Fe~II], Pa $\beta$, and Br $\gamma$ lines for J162145.1, which drives MHO 2157. In panel (a), the black dashed line is the jet/outflow position angle. The red contours show the [Fe~II] jet; the contour levels are at a 5-$\sigma$ and 10-$\sigma$ level. The position offset is with respect to the target position. North is up, east is to the left. }
     \label{images-pBD7}
  \end{figure*}      

J162145.1 drives the most spectacular and spatially extended atomic jet and molecular outflow seen in our sample (Fig.~\ref{images-pBD7}a). The wide-angled H$_{2}$ molecular outflow, MHO 2157, extends to a length of about 600 au and about 300 au in width eastward of the driving source (color map in Fig.~\ref{images-pBD7}a). In contrast, on the western side, we only see traces of the dense walls of a wide outflow cavity, which extend to about 400 au from the driving source. 

The atomic jet driven by J162145.1 is also spatially extended, as seen in the [Fe~II] 1.64 $\micron$ spectro-image (red contours in Fig.~\ref{images-pBD7}a). The jet shows two bright clumps and extends to a length of about 600 au eastward of the driving source. The jet is much narrower and collimated than the molecular outflow, with a width of only about 100 au. As seen in Fig.~\ref{images-pBD7}a, the jet position angle (dashed line) overlaps with the molecular outflow and the collimated jet is located at the center of the outflow. As with the one-sided molecular outflow, the atomic jet is also only seen eastward of the driving source, with only a few faint [Fe~II] traces seen in the form of small knots on the western side (Fig.~\ref{images-pBD7}a). Both the H$_{2}$ outflow and the [Fe~II] jet are red-shifted; the peak velocity of the [Fe~II] jet is $\sim$10 times higher than the H$_{2}$ outflow (Table~\ref{out-lines}). 

Such one-sided jets/outflows that are much more prominent or brighter on one side of the disc than the other indicate a strong asymmetry in the jet/outflow structure. We refer to the simulations by \citet{tsukamoto+20}, which show that the development of a pseudo-disc warp can lead to such an asymmetric outflow structure. As the warp forms, the accretion flow and magnetic field become asymmetric, which in turn causes the outflow to be stronger and faster on one side. The jet/outflow velocity becomes asymmetric and higher in the region above the disc, while the opposite side remains weaker. This asymmetry is a natural outcome of the interaction between the warped disc, the magnetic field configuration, and the launching mechanism of the outflow \citep{tsukamoto+20}. 

We therefore have the first such case among proto-brown dwarfs where a collimated, high-velocity jet overlapped on a wide-angled low-velocity outflow have been simultaneously observed (Fig.~\ref{images-pBD7}a). This Class~I proto-brown dwarf has an edge-on, compact disc at an 80 $\deg$ inclination, with some substructure \citep{shoshi+25}. The asymmetric structure of the jet/outflow in our observations indicate the presence of a warped disc in this system; otherwise both outflow lobes would have been visible given it's edge-on inclination.

Some alternate possibilities for the strong asymmetry in the jet/outflow structure include strong inhomogeneities/different extinction in the surrounding medium. Figure A3 reveals an important asymmetry in the medium surrounding this source, with the 24 $\mu$m emission being much stronger to the west of the source, where the outflow is seen. Similar asymmetries due to the surrounding medium were noted for the HH~1165 jet \citep{riaz+17}. Asymmetric outflows are also seen in cases where turbulence or deflection could perturb the jet launching region \citep[e.g.][]{fernandez-lopez+13,mignon-risse+21}. 

Figures~\ref{images-pBD7}b,c show the Pa $\beta$ and Br $\gamma$ spectro-images for J162145.1. The structure in the accretion diagnostics is compact, with a size of $\sim$100-200 au. Both of these lines are also red-shifted, with a peak velocity of $\sim$ +80 -- +90 km/s (Table~\ref{acc-lines}). 

\subsubsection{MHO 2137 driven by Oph-emb 9}

\begin{figure*}
  \centering        
     \includegraphics[width=6in]{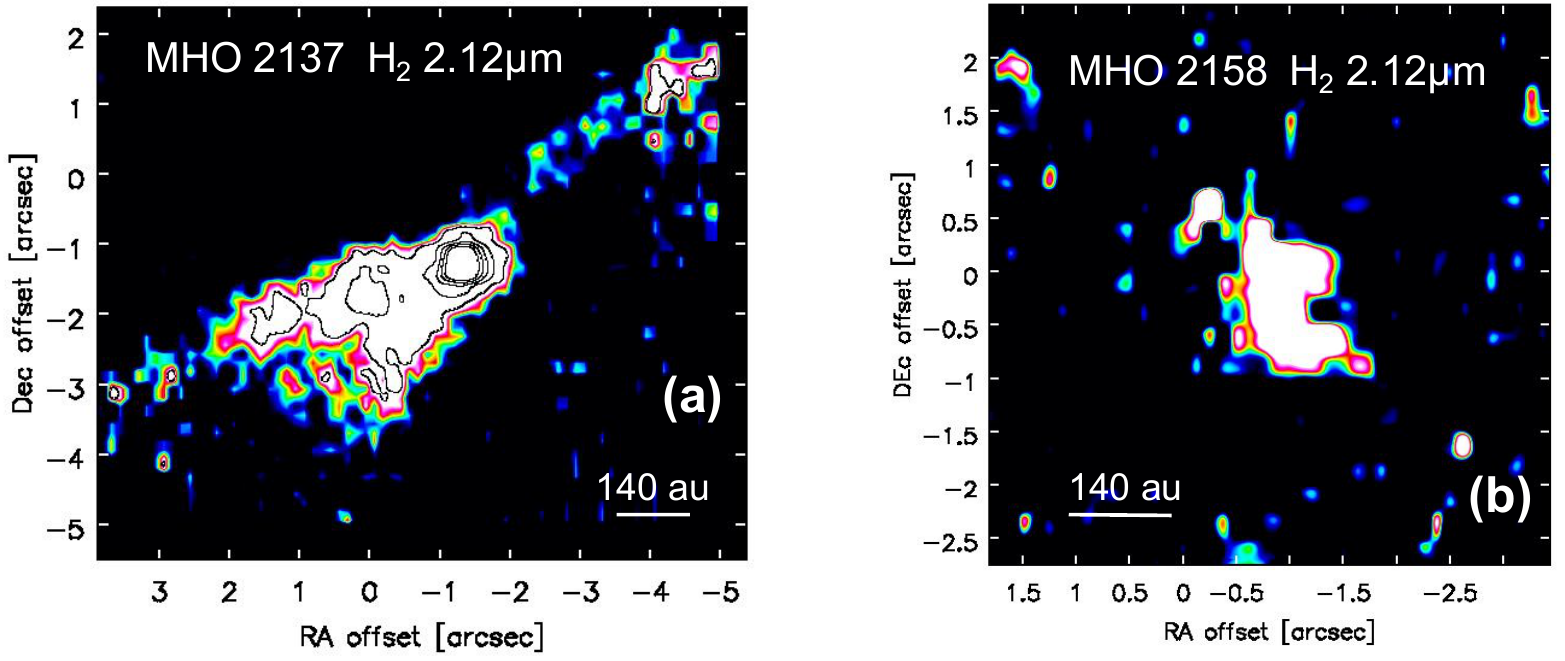}		\\	\vspace{0.2in}
     \includegraphics[width=6in]{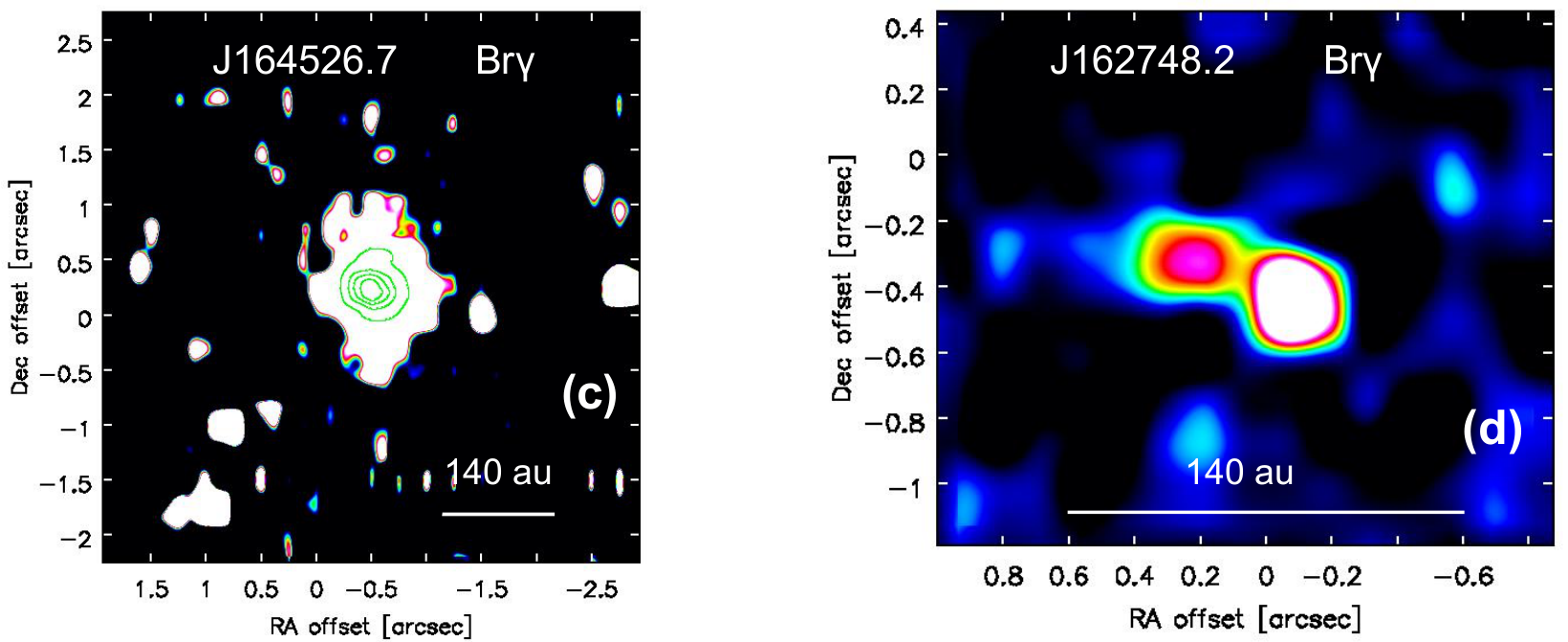}     
     \caption{The continuum-subtracted integrated intensity maps (moment 0 maps) in the H$_{2}$ and Br $\gamma$ lines for Oph-emb 9 (MHO 2137), Oph-emb 18 (MHO 2158), J164526.7 and J162748.2. }
     \label{images-2}
  \end{figure*}

Oph-emb 9 drives a broad, extended H$_{2}$ molecular outflow, MHO 2137 (Fig.~\ref{images-2}a), The approximate length and width of the outflow is $\sim$600 au and $\sim$400 au, respectively. The peak H$_{2}$ line emission is blue-shifted by -44 km/s. None of the [Fe~II] lines show similar extended emission, indicating the absence of an extended atomic jet. 

\subsubsection{MHO 2158 driven by Oph-emb 18}

The driving source of MHO 2158 is Oph-emb 18. This is a Class I object with a compact ($<$14 au) disc \citep[]{cieza+19}. MHO 2158 is a much more compact H$_{2}$ outflow than others, with a size of about 200 au (Fig.~\ref{images-2}b). The peak H$_{2}$ emission is red-shifted by +11 km/s. None of the other lines including [Fe~II] show any extended emission. 

\subsubsection{High-velocity jet driven by J164526.7}

The [Fe~II] jet driven by J164526.7 has the highest velocity compared to the other targets, with a blue-shifted peak velocity of -843 km/s. However, no extended emission is seen in any of the [Fe~II] spectro-images. A relatively elongated structure is seen in the Br$\gamma$ image for J164526.7 (Fig.~\ref{images-2}c), with a peak red-shifted velocity of +538 km/s. We may be looking along an accretion column where high-velocity accretion material is falling onto the central source, moving away from the observer. The Br$\gamma$ emission could be partially tracing the outflow, or could be contaminated by the outflow emission. 

\subsubsection{Unusual Br$\gamma$ structure in J162748.2}

J162748.2 is a Class I object with a compact ($<$14 au) disc \citep[]{cieza+19}. The spectro-image in the Br$\gamma$ line (Fig.~\ref{images-2}d) shows two lobes of different brightness. The whole structure has a peak velocity of +80 km/s. The remaining lines including the outflow/jet diagnostics show compact emission centered on the source. 

\section{Discussion}
\label{discussion}

\subsection{Comparison with low-mass protostars}
\label{proto}

\begin{figure*}
  \centering        
     \includegraphics[width=3in]{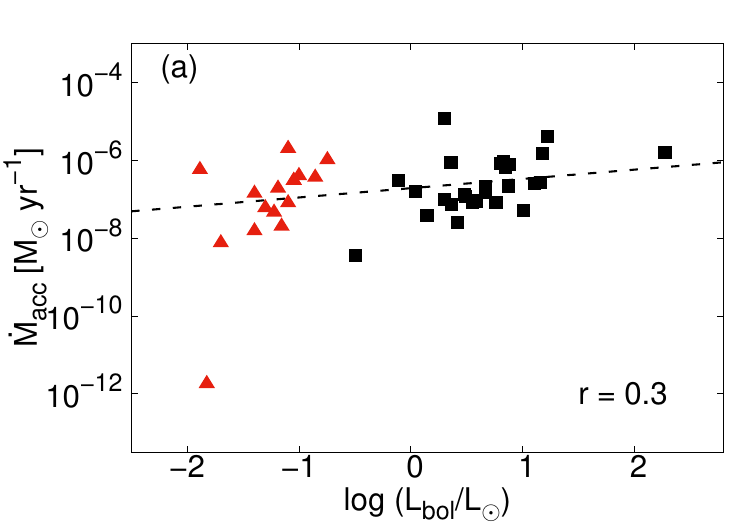}		
     \includegraphics[width=3in]{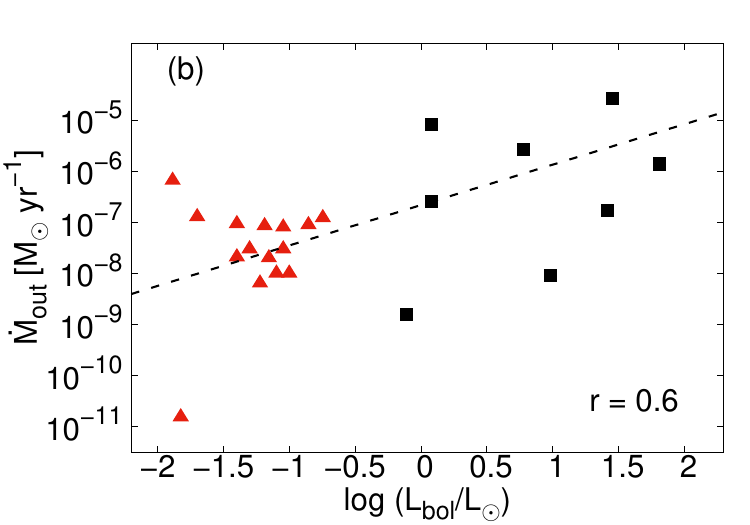}     
     \includegraphics[width=3in]{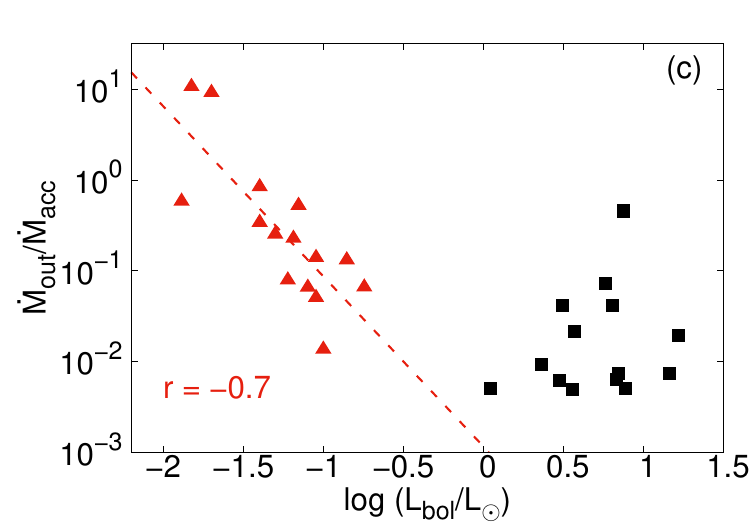}	
     \caption{A comparison of accretion and outflow activity rates in proto-brown dwarfs (red triangles) with low-mass protostars (black squares). {\bf (a)} $\dot{M}_{\rm acc}$ vs. $L_{\rm bol}$. The $\dot{M}_{\rm acc}$ measurements are derived using the Br$\gamma$ line. The black dashed line shows the best-fit to the proto-brown dwarf and protostar samples. The proto-brown dwarf target J162138.7 has been excluded from this best-fit. {\bf (b)} $\dot{M}_{\rm out}$ vs. $L_{\rm bol}$. The $\dot{M}_{\rm out}$ measurements are derived using the [Fe~II] line. The black dashed line shows the best-fit to the proto-brown dwarf and protostar samples. The proto-brown dwarf target J162138.7 has been excluded from the best-fit relation. {\bf (c)} The jet efficiency ($\dot{M}_{\rm out}$/$\dot{M}_{\rm acc}$) vs. $L_{\rm bol}$. Here, $\dot{M}_{\rm out}$ is the average value derived using the [Fe~II] and H$_{2}$ lines, and $\dot{M}_{\rm acc}$ is derived using the Br$\gamma$ line. The red dashed line is the best-fit to {\it only} the proto-brown dwarf sample. J162138.7 is included in this fit. No correlation is seen for the protostar sample. The correlation coefficient (r) is noted in these plots. The errors on $L_{\rm bol}$ and the activity rates are 20\%-40\%. }
     \label{protostars}
  \end{figure*}

Figure~\ref{protostars} shows a comparison of the accretion and outflow rates for our proto-brown dwarf candidates with low-mass protostars. Also included are the targets observed in \citet{riaz+bally21}. The data for protostars are from \citet{nisini+05}, \citet{davis+11}, and \citet{antoniucci+14}. The one outlier J162138.7 in the proto-brown dwarf sample has been excluded from the best-fit relations. 

The trends seen in Fig.~\ref{protostars} are similar to what was first reported in \citet{riaz+bally21}, namely,

\begin{itemize}

\item
The mass accretion and outflow rates for the proto-brown dwarfs are within the range observed for the low-mass protostars.

\item
The best-fit relation between $\dot{M}_{\rm acc}$ and $L_{\rm bol}$ is nearly flat for the combined sample of proto-brown dwarfs and protostars, with a correlation coefficient {\it r} = 0.3 (Fig.~\ref{protostars}a). This basically shows that no particular decline is seen in the accretion rate with decreasing luminosities. 

\item
The outflow rates for the proto-brown dwarfs are nearly constant with $L_{\rm bol}$, unlike the protostars that show a slight decline in the outflow activity with decreasing $L_{\rm bol}$ (Fig.~\ref{protostars}b). The best-fit relation for the combined sample has a correlation coefficient {\it r} = 0.6. A few of the lowest luminosity proto-brown dwarfs show outflow rates in excess of this relation.

\item
The jet efficiencies ($\dot{M}_{\rm out}$/$\dot{M}_{\rm acc}$) for the proto-brown dwarfs show a clear rise with decreasing luminosities (Fig.~\ref{protostars}c). The best-fit relation to {\it only} the proto-brown dwarf sample has a high anti-correlation coefficient of {\it r} = -0.7. In contrast, no clear correlation is seen for the protostar sample. 

\end{itemize}

The rise in the jet efficiencies with $L_{\rm bol}$ for the proto-brown dwarfs is an observed trend and suggests that the lowest luminosity proto-brown dwarfs expel more infalling material via jet/outflow activity than the comparatively more luminous ones. This is consistent with the simulations of \citet{machida+09} where it was shown that proto-brown dwarfs could expel as high as 50\%-70\% of the material in the form of jet/outflow activity during the main accretion phase, and this makes it possible for them to reach a final mass below the sub-stellar limit. 

\subsection{Possible formation mechanisms}

We started our observational survey with a small sample of very faint and red objects (Fig.~\ref{NIR-cmd}). Our near-infrared spectro-imaging observations have confirmed that these objects are very young and in their main accretion phase, as evidenced by their strong accretion and outflow activity. The high jet efficiencies (Sect.~\ref{proto}) further indicate that these will likely evolve into sub-stellar or even planetary mass objects. We now look into their possible formation mechanisms comparing these observational signatures with the predictions from the various brown dwarf formation models. 

As noted in the introduction, the proto-brown dwarf-to-protostar ratio among the Class 0/I objects in $\rho$ Oph is $\sim 1.5$, which is quite high. Broadly speaking, there are two ways one can produce a brown dwarf: to form them by themselves in a very low-mass core, or produce them together with stars in a high-mass core and liberate or eject them before they accrete a significant amount of mass. 

\subsubsection{Very low-mass cores}

The seemingly simplest explanation is that if we wish to form a, say, $10 M_{\rm Jup}$ brown dwarf we do so from a $\sim 20 - 30 M_{\rm Jup}$ prestellar core (allowing for some inefficiency in accretion).   However, the problem we have is that forming a {\em bound}, say, $20 M_{\rm Jup}$ core is extremely difficult.  The Jeans mass in a typical GMC is around $1 M_\odot$, and to form bound very low-mass cores seems very unlikely and around $10^5$ unbound low-mass cores should be found for every bound core \citep[see e.g.][and references therein]{goodwin+whitworth07}.  A determination of the core mass function (CMF) of $\rho$ Oph by \citet[][see esp. their fig. 17]{ladjelate+20} using {\em Herschel} data shows a CMF of robust cores peaking only slightly lower than the expected $\sim 1 M_\odot$ \citep[cf.][for Orion B]{konyves+20}.  There is a population of starless cores peaking at sub-stellar masses, but the vast majority of these would need to be bound to produce a significant isolated brown dwarf population, which seems highly unlikely \citep[see e.g.][and references therein]{goodwin+whitworth07}.

\subsubsection{Liberation from higher-mass cores}

Typical solar-mass cores produce between one and a few initially brown dwarf-mass objects close to the opacity limit for fragmentation.  If these objects stay in the core they can quickly accrete to stellar masses, however, if they can be rapidly liberated they will appear as isolated, brown dwarfs \citep[as initially suggested by][]{reipurth+clarke01}.

Given the proto-brown dwarf-to-protostar ratio of $\sim 1.5$ we need to produce, on average, 1 or 2 proto-brown dwarfs per protostar.  At the two extremes are that every core produces and liberates 1 or 2 brown dwarfs, or that particularly massive cores each produce and liberate several brown dwarfs.

One possible mechanism is ejection \citep{reipurth+clarke01}, this must happen very quickly which is expected, however they must all seemingly always retain a significant envelope/disc.  In a violent ejection one would expect to lose any gaseous envelope, leaving naked class II/III brown dwarfs \citep[e.g.][]{goodwin+kroupa05}.

The gentle liberation of a wide brown dwarf companion by an encounter could retain an envelope \citep{goodwin+whitworth07}.  However, this requires an encounter sufficient to unbind the wide companion which must have occured very quickly in almost all systems, and given the relatively low-density of $\rho$ Oph, encounters are expected to be rare because $\rho$ Oph is both low-density (a few stars pc$^{-3}$), and dynamically young as it is much less than a crossing time old \citep[see][]{evans+09}.

\subsubsection{Photo-erosion}

One might avoid the problem of forming bound very low-mass cores by ablating a larger core with strong EUV radiation, as suggested by \citet{whitworth+zinnecker04}.  

Oph-emb 9, Oph-emb 22, Oph-emb 7, and J162748.2 are objects irradiated by {\em relatively} massive B/Be stars in their close vicinity (Figs.~\ref{targs4-5};~\ref{targ1};~\ref{targ3}), and are possible cases of externally heated dense proto-brown dwarf cores. The spectra for these targets are clearly dominated by ionized lines, most notably, there is stronger emission in the ionized lines than the known jet/outflow and accretion diagnostics (Figs.~\ref{spec-targ1};~\ref{spec-targ5};~\ref{spec-targ4};~\ref{spec-targ10}). This is unlike the typical spectral features seen in Class 0/I sub-stellar YSOs \citep[e.g.][]{riaz+bally21}.

The UV radiation field in $\rho$ Oph is reasonably strong, with $G_0 \sim 10 - 100$ \citep{liseau+99}, so these proto-brown dwarf candidates {\em may} have formed via photo-erosion; however, this is much lower than the EUV field required by \citet{whitworth+zinnecker04}.  One could argue that the CMF found by \citet{ladjelate+20} has been slightly modified by ablation. However, it seems very unlikely that a significant population of high mass cores have been albated to very low masses to create this population of embedded brown dwarfs.

Photoerosion has been mentioned in previous theoretical works to be very inefficient \citep[e.g.][]{whitworth18}. Recent work by \citet{almendros-abad+23} in NGC 2244 suggests that some brown dwarfs seem to be closer to OB stars than to low-mass stars, consistent with the photo-erosion scenario.

\subsubsection{Disc Fragmentation}

Disc fragmentation due to gravitational instability has been argued to be a viable alternative mechanism to form brown dwarfs. Simulations have shown that massive, extended discs will sometimes form around Sun-like stars and that these discs will then fragment, producing multiple brown dwarfs and planetary mass objects \citep[e.g.][]{stam+07,li+15}.

\vspace{0.1in}

\begin{itemize}

\item 

{\bf The case of ISO-Oph 150} \\

ISO-Oph 150 appears to be a strong case of formation via disc fragmentation, followed by ejection. As seen in Fig.~\ref{targ9-2}, this object lies just 2,000 au from the solar-type protostar ISO-Oph 147. We see a bright extended spiral-like structure (labelled `remnant disc' in Fig.~\ref{targ9-2}) towards the north-west of this protostar, which could be the remnant of a massive circumstellar disc around it. Such large discs showing possible signs of gravitational fragmentation followed by ejection of low-mass objects have been observed in the past \citep[e.g.][]{Weber:2023a, Weber:2025a}.

Similar extended spiral-like structures around a central solar-type star, with about six fragments of brown dwarfs and planetary mass objects scattered around it, are seen in the disc fragmentation simulations by \citet{stamatellos+whitworth09} and \citet{li+15}. Typically, 5-12 sub-stellar/planetary mass objects form in a fragmenting disc, and many of them are liberated from the disc. At about 5000 yr in these simulations, the substellar/planetary mass fragments lie at projected separations of $<$0.1 pc from the central star+disc system, see Fig.~\ref{fragmenting-disc} and Fig.~1 in \citet{stam+07}.

   \begin{figure}
  \centering              
     \includegraphics[width=1\columnwidth]{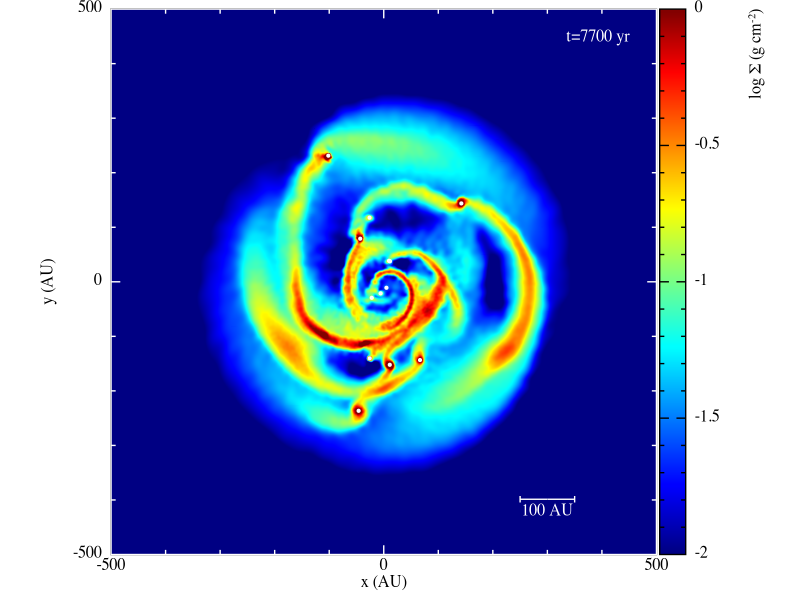}
     \caption{Snapshot from a simulation of a fragmenting massive circumstellar disc that produces 13 sub-stellar/planetary mass objects.}
     \label{fragmenting-disc}
  \end{figure}  

The ejected fragments in these simulations move away from the central star+disc system at velocities that are expected to be red-shifted by $\sim$1-5 km/s with respect to the cloud systemic velocity. A similar range of red-shifted velocities of $+0.99$ to $+5.6 {\rm km s^{-1}}$ has been measured for ISO-Oph 150 in the C$^{18}$O (2-1) ALMA molecular line observations \citep{kamazaki+19}. These observed signatures suggest that ISO-Oph 150 could be a fragment formed via the fragmentation of the disc around the protostar ISO-Oph 147.

\vspace{0.2in}

\item 

{\bf Accretion-rate-luminosity Relation}	\\

The accretion rates of the objects may also be related to their formation mechanism. Figure~\ref{protostars}a presents a rather flat relation between the accretion rates of proto-brown dwarfs and protostars, with a low correlation coefficient of 0.3 (a value of zero implies no correlation). This shows that there is no significant change in the accretion activity levels between the two groups. 
This is not in agreement with the well-established relation between the mass accretion rate and the mass of the object, that is, $\dot{M}_{\rm acc}~\propto$ $M_{*}^{\alpha}$, where $\alpha \sim~$1.0 - 2.8, albeit with a large scatter. This relation holds from intermediate-mass stars down to brown dwarfs and has been used to imply a common formation mechanism across a wide range in masses 
\citep[e.g.][]{calvet+04,natta+04,antoniucci+11,biazzo+12,almendros-abad+24}. Therefore, one should expect  much lower accretion rates for the sub-stellar/planetary mass objects in our observed sample, which we do not see.

On the other hand, a key prediction of the disc fragmentation model \citep{stamatellos+whitworth09,stamatellos+herczeg15} is that ejected low-mass objects exhibit mass accretion rates that are independent of their mass; many of the low-mass objects, including sub-stellar/planetary mass objects, exhibit higher accretion rates than that expected from the established $\dot{M}_{\rm acc}-M_{*}$ relation. In fact,  \cite{stamatellos+herczeg15} find a rather flat distribution at low masses, which is consistent with our observations. This is because after an object forms in the fragmenting disc, both the fragment and its disc accrete material from the parent circumstellar disc. How much material ends up in the object and how much remains in its disc depends stochastically on the object's orbital motion, encounters with other fragments, tidal truncation and the timing of its ejection from the parent disc. Consequently, objects with similar final masses can retain very different discs, while objects of different masses can have comparable disc reservoirs. Since the later accretion rate is governed primarily by the mass and viscous evolution of the retained disc, rather than directly by the mass of the central object, the simulations predict no correlation between $\dot M_{\rm acc}$ and $M_*$ \citep{stamatellos+herczeg15}.

Therefore, the observed flat relation in Fig.~\ref{protostars}a suggests that the sub-stellar/planetary mass objects in our sample could have formed via disc fragmentation and ejection rather than in-situ through the collapse of isolated low-mass prestellar cores. Or, at least, enough brown dwarfs have been produced by this mechanism to erase the relationship in the whole sample (ie. most of the sample were produced by this mechanism).

We note that it would be nice if we could directly compare the observations with the simulations, however, the simulations give us $M_*$, and it is unknown exactly how this would relate to the $L_{\rm bol}$ we actually measure (we presume there is a strong correlation, but quite how $L_{\rm bol} \propto M_*$ is unknown).

\end{itemize}
 
\section{Conclusions}

We have observed nine very faint, relatively isolated red objects in the $\rho$ Oph star forming region with J$>16$ mags and (J-K)$>2$.  All objects show strong accretion and outflow activity, which confirms their youth and that they are still in their main accretion phase. The sub-stellar bolometric luminosities of only 0.015 - 0.065 $L_{\odot}$ in the present epoch combined with the high jet efficiencies further indicates that these will evolve into brown dwarfs or giant planetary mass objects.

We find that both the accretion rates and outflow rates of the young brown dwarfs show little or no trend with $L_{\rm bol}$ but the jet efficiencies (ratio of outflow rate to accretion rate) shows a strong negative correlation with $L_{\rm bol}$. Interestingly, the $\dot{M}_{\rm out}/\dot{M}_{\rm acc}$ relationship present in the brown dwarfs appears completely absent in the low-mass protostars (if anything, it reverses). 

We examine a variety of possible formation mechanisms for these embedded brown dwarfs and conclude that disc fragmentation followed by liberation \citep[e.g.][]{stam+07, stamatellos+whitworth09,li+15} is the most plausible formation mechanism.  In particular, this formation mechanism predicts higher accretion rates in very low mass objects than might be expected, with no mass-dependency \citep{stamatellos+herczeg15}, which is what is observed.

\section*{Acknowledgements}

Based on the observations made with ESO Telescopes at the Paranal Observatory under programme ID 115.284G and 115.284J (PI: B. Riaz). The MHO catalogue is maintained and hosted by Dirk Froebrich, Centre for Astrophysisc and Planetary Science, University of Kent.\footnote{https://sites.google.com/view/dirkfroebrichwebpages/home/mho-catalogue?authuser=0}

\section*{Data Availability}

The data presented here can be accessed through the ESO archive facility.

\bibliographystyle{mnras}
\bibliography{rhooph}

\clearpage

\appendix

\section{Large-scale maps}
\label{maps}

All of the maps here are from the {\it Spitzer} core-to-disk survey in the MIPS 24 $\micron$ band. The targets are marked by white circles; the brightest stars in their surroundings are marked by green circles. The object names are labelled. 

 \begin{figure*}
  \centering              
     \includegraphics[width=4.75in]{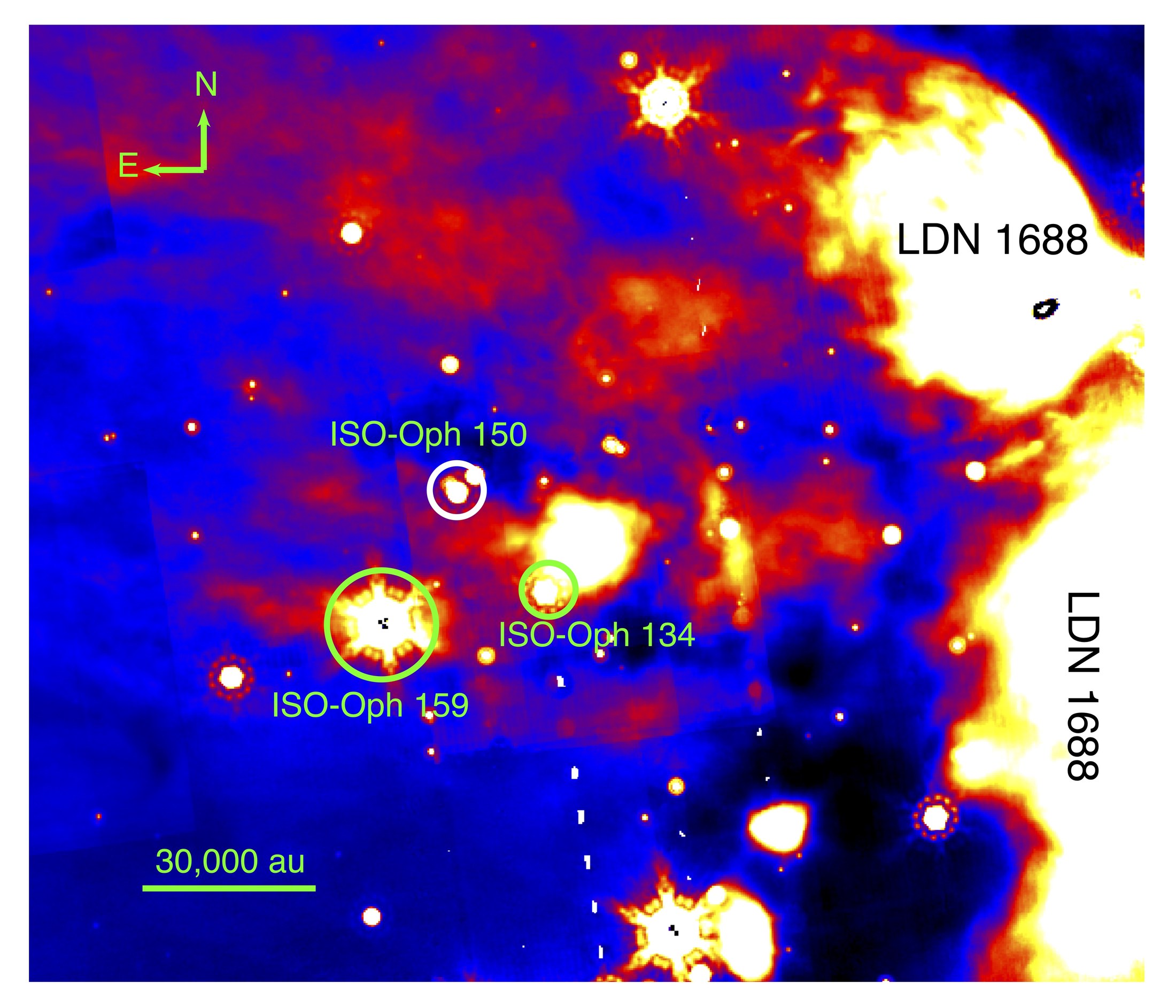}
     \caption{Spitzer/MIPS1 map for ISO-Oph 150. }
     \label{targ9-1}
  \end{figure*}   

 \begin{figure*}
  \centering              
     \includegraphics[width=5in]{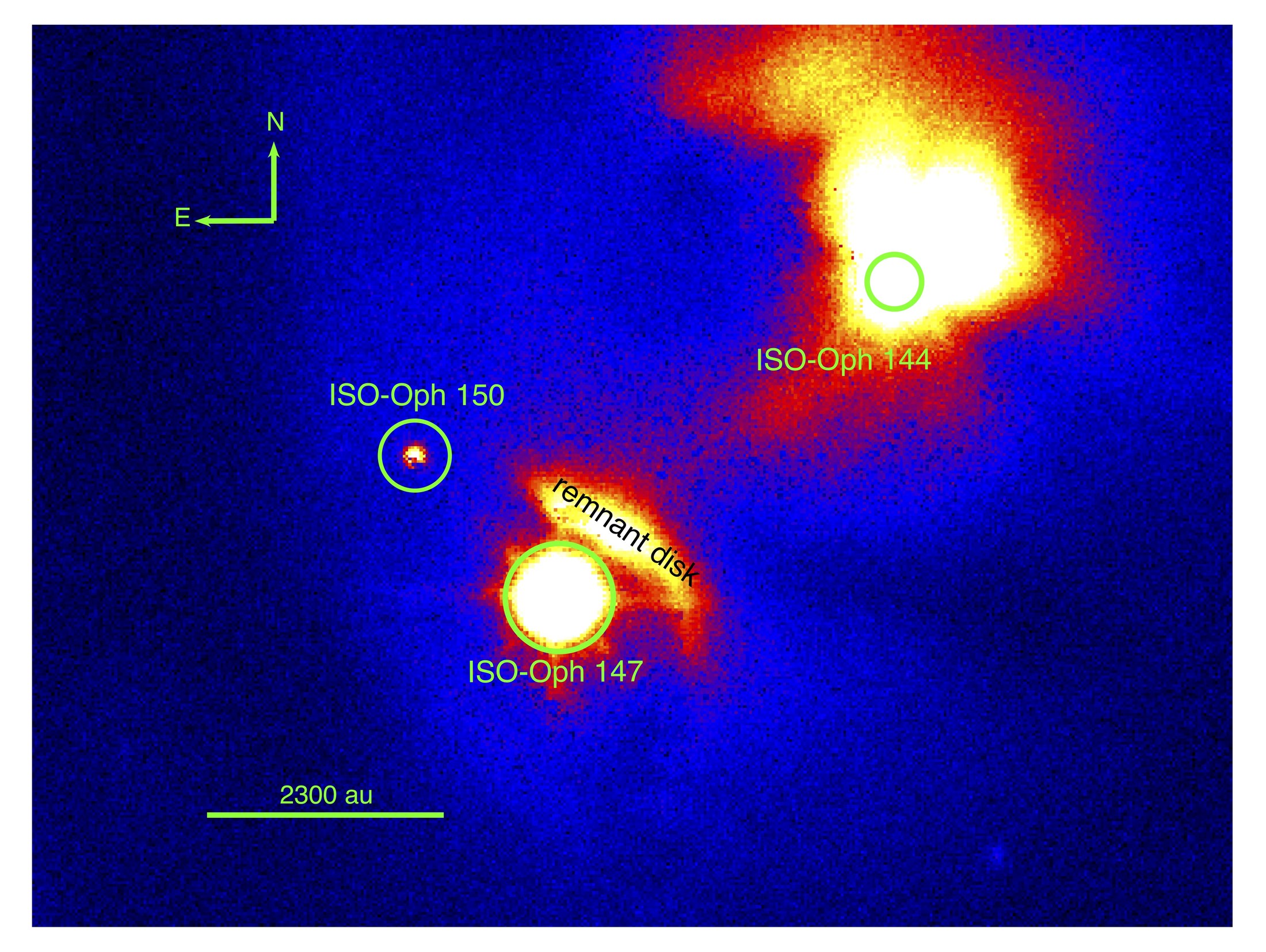}
     \caption{A zoomed-in Spitzer/MIPS1 image for ISO-Oph 150. }
     \label{targ9-2}
  \end{figure*}

   \begin{figure*}
  \centering              
     \includegraphics[width=5in]{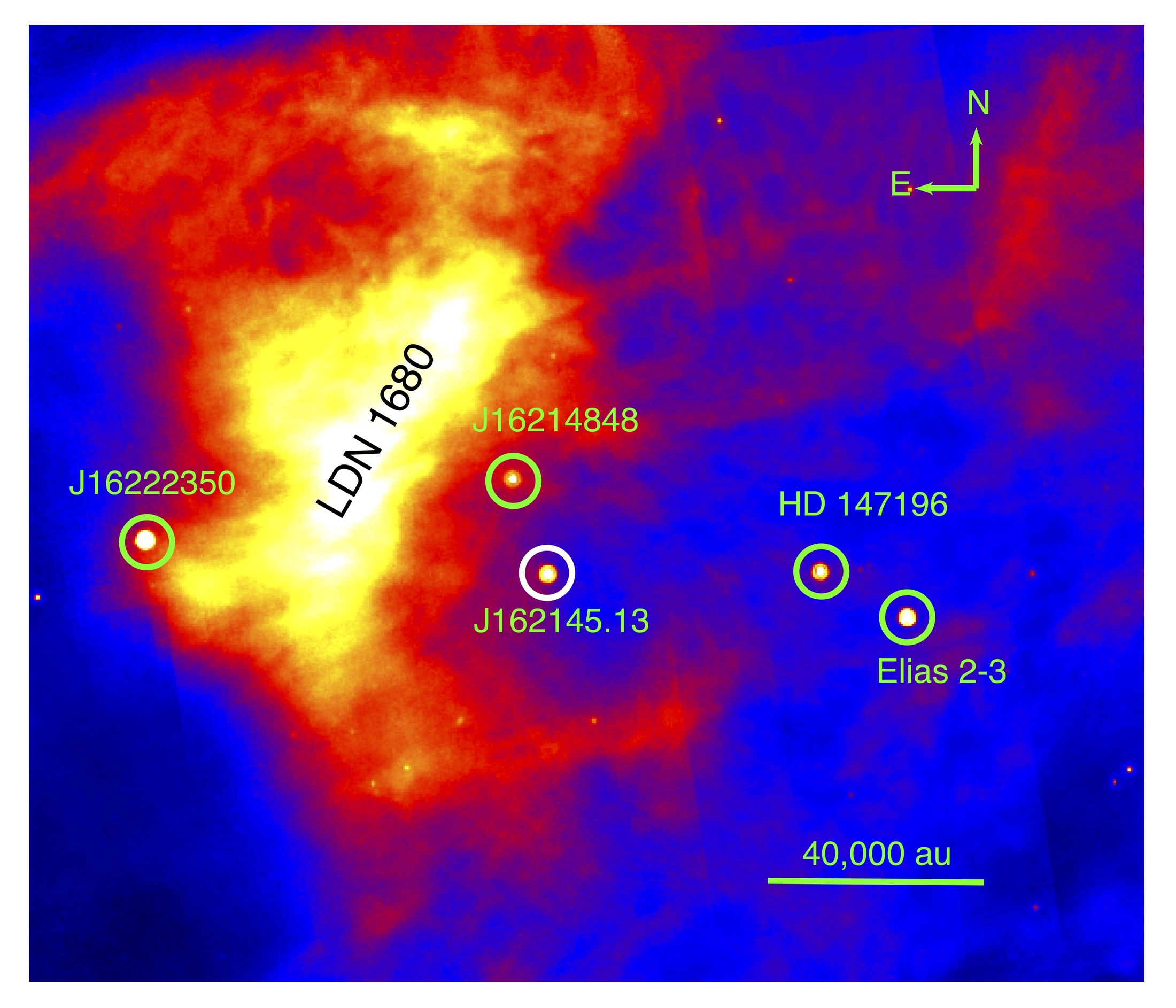}
     \caption{Spitzer/MIPS1 map for J162145.1. }
     \label{pBD7}
  \end{figure*}

   \begin{figure*}
  \centering              
     \includegraphics[width=5in]{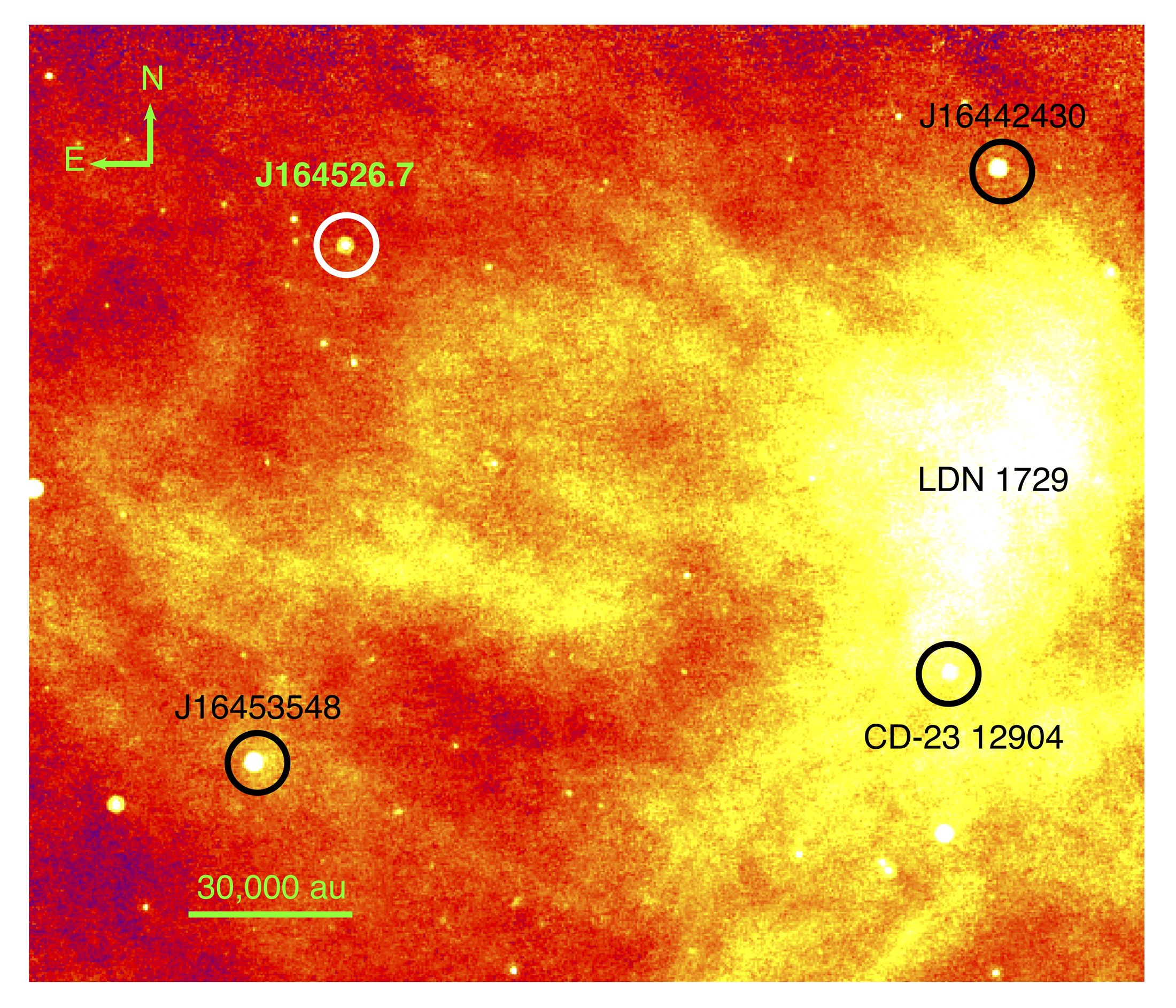}
     \caption{Spitzer/MIPS1 map for J164526.7. }
     \label{targ11}
  \end{figure*}

   \begin{figure*}
  \centering              
     \includegraphics[width=5in]{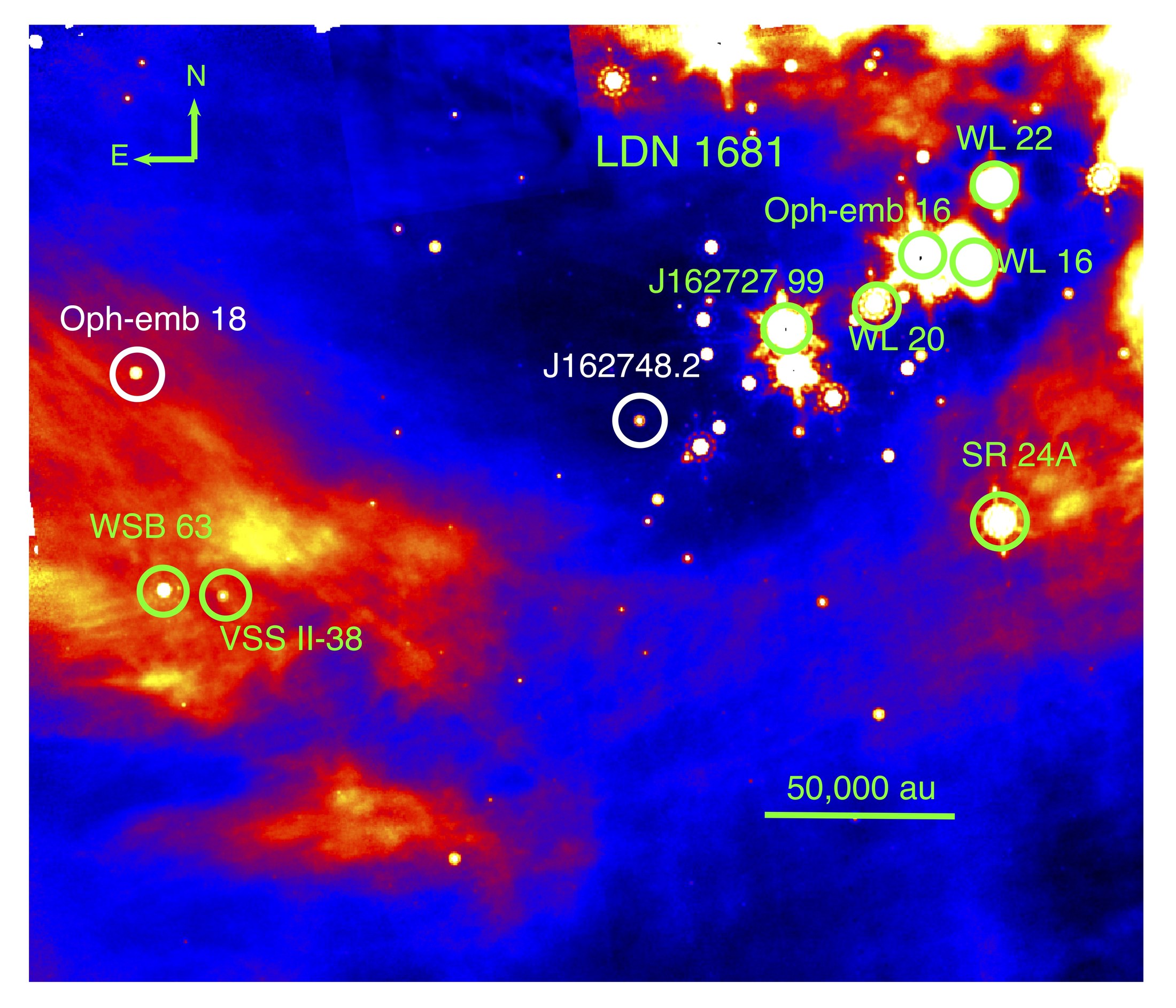}
     \caption{Spitzer/MIPS1 map for Oph-emb 18 and J162748.2 (marked by white circles).  }
     \label{targ3}
  \end{figure*}

     \begin{figure*}
  \centering              
     \includegraphics[width=5in]{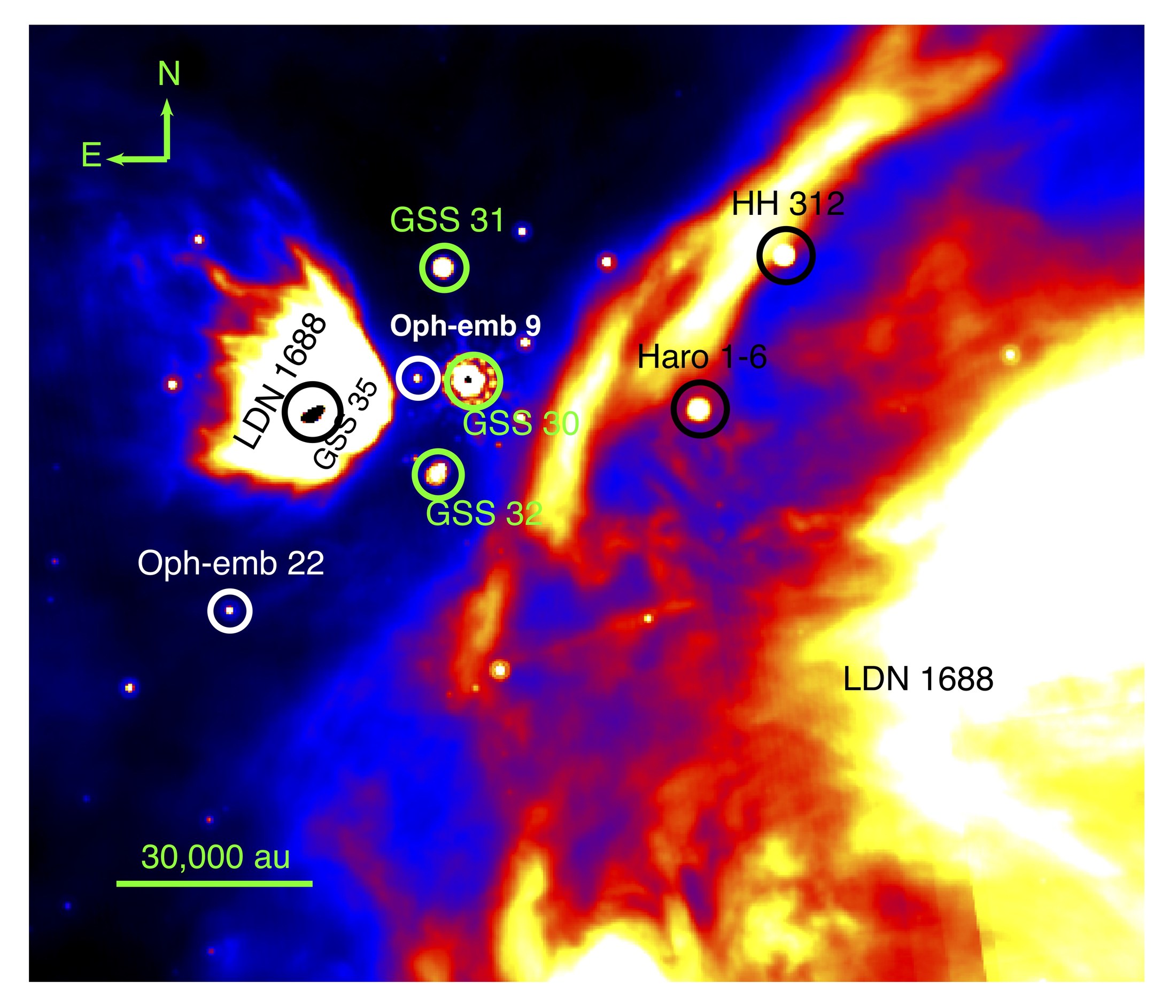}
     \caption{Spitzer/MIPS1 map for Oph-emb 9 and Oph-emb 22 (marked by white circles).  }
     \label{targs4-5}
  \end{figure*}      

       \begin{figure*}
  \centering              
     \includegraphics[width=4.5in]{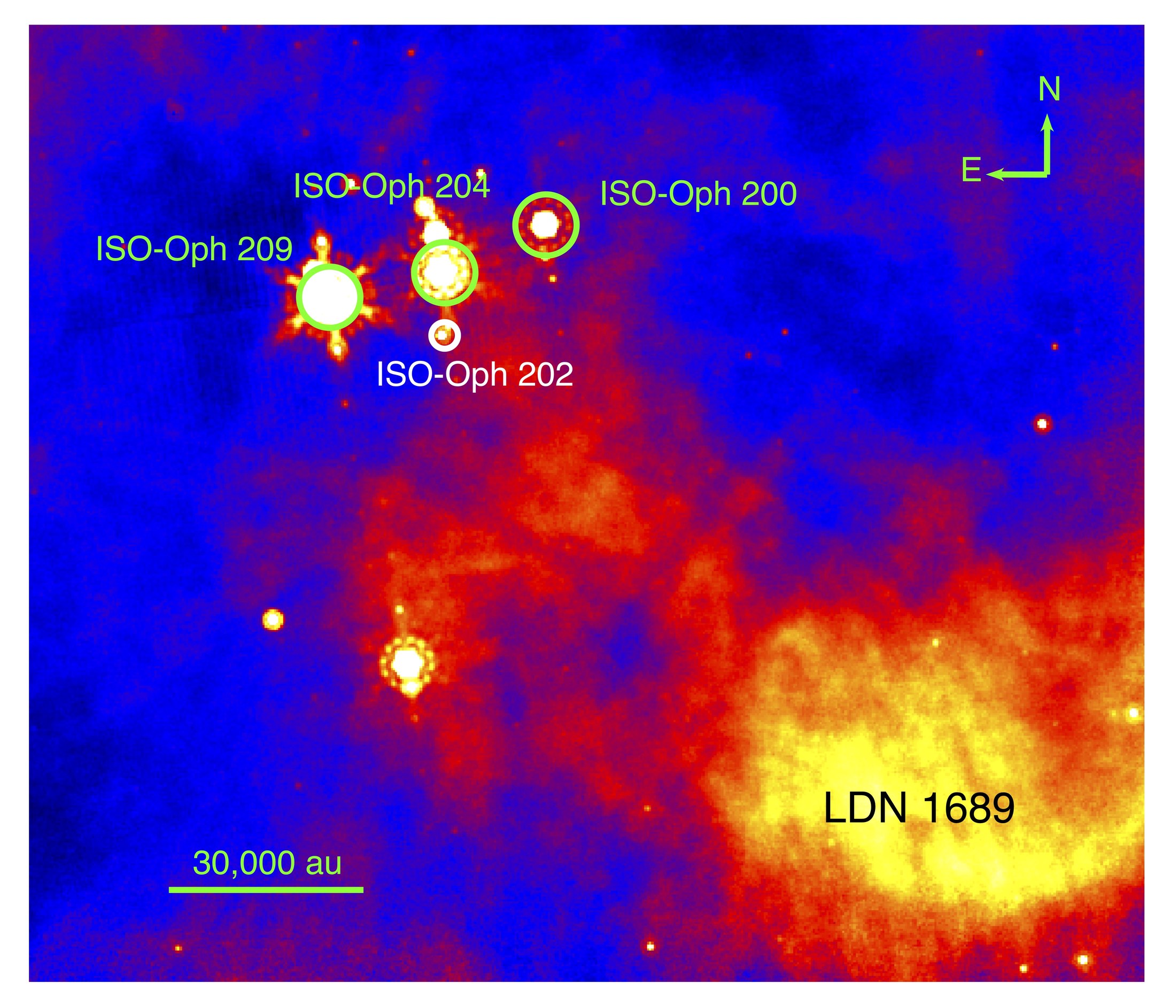}
     \caption{Spitzer/MIPS1 map for Oph-emb 7. }
     \label{targ1}
  \end{figure*}

       \begin{figure*}
  \centering              
     \includegraphics[width=5in]{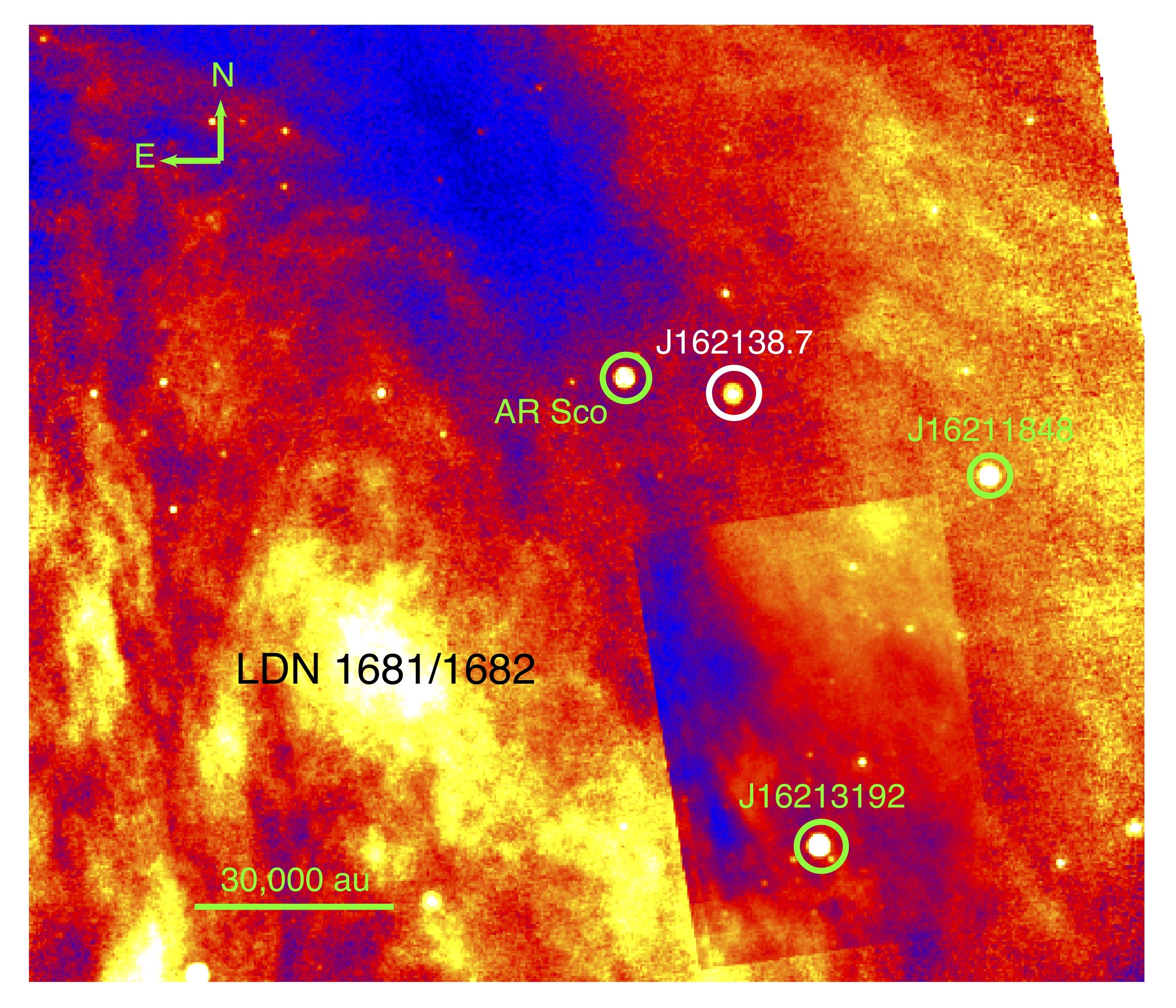}
     \caption{Spitzer/MIPS1 map for J162138.7. }
     \label{targ6}
  \end{figure*}

\section{Spectra and Line Intensities}  
\label{spectra}

The near-infrared spectra for the targets are shown in Figures~B1-B9. The line fluxes and line center velocities for the H$_{2}$ and [Fe~II] lines used to derive the outflow rates are listed in Table~\ref{out-lines}, while the fluxes and velocities for the Br$\gamma$ and Pa$\beta$ lines used in the derivation of the accretion rates are listed in Table~\ref{acc-lines}. 

\begin{table*}
\centering
\caption{H$_{2}$ and [Fe~II] Line Parameters}
\label{out-lines}
\begin{threeparttable}
\begin{tabular}{l|ccc|ccc} 
\hline
			& \multicolumn{3}{c}{H$_{2}$ lines}  & \multicolumn{3}{c}{[Fe~II] lines}   \\
\hline
Object		& $\lambda_{\rm line}$\tnote{a} & Velocity\tnote{b} & Integrated Flux\tnote{c} 	& $\lambda_{\rm line}$ & Velocity & Integrated Flux \\
\hline
			& ($\micron$) & (km s$^{-1}$) & (erg s$^{-1}$ cm$^{-2}$) & ($\micron$) & (km s$^{-1}$) & (erg s$^{-1}$ cm$^{-2}$) \\
\hline 
ISO-Oph 150	& 1.7008  &  -81  &  2.77E-15  & 1.5332  &  -57  &   2.50E-15   \\
J162145.1		& 2.1219   &   +11  &  1.60E-14   &  1.6441   &  +99   &    2.93E-14	\\
J164526.7		& 1.5243   &    -69   &    1.26E-15   &  1.2531   &   -843   &  1.51E-14 \\
Oph-emb 18	&  2.1219   &   +11   &    6.98E-15   & 1.5336   &   +23   &   1.85E-15	\\
J162748.2		&  2.1219   &   +11  &     6.75E-15  &  1.6031  &   +390   &    1.63E-15 \\
Oph-emb 9	&  1.7010   &    -44   &    6.78E-15  &  1.6443   &  +135   &    4.47E-15 \\
Oph-emb 22 	&  2.1217   &    -24   &    3.84E-14   &  1.6031  &   +390   &    2.13E-15  \\
Oph-emb 7	&  2.1250   &  +443   &    1.06E-15  &  1.6033   &  +427   &    2.03E-15  \\
J162138.7		& 1.9581  &   +166  &     6.93E-18   & 1.5336   &   +23  &    4.42E-18  \\
\hline
\end{tabular}
\begin{tablenotes}
\item[a] The line centre wavelength.
\item[b] The line centre velocity. The uncertainty on the velocity measurement is $\sim$20 per cent. 
\item[c] The error on flux measurements is 20-30 per cent.
\end{tablenotes}
\end{threeparttable}
\end{table*}

\begin{table*}
\centering
\caption{Br$\gamma$ and Pa$\beta$ Line Parameters}
\label{acc-lines}
\begin{threeparttable}
\begin{tabular}{l|ccc|ccc} 
\hline
			& \multicolumn{3}{c}{Br$\gamma$}  & \multicolumn{3}{c}{Pa$\beta$}   \\
\hline
Object		& $\lambda_{\rm line}$\tnote{a} & Velocity\tnote{b} & Integrated Flux\tnote{c} 	& $\lambda_{\rm line}$ & Velocity & Integrated Flux \\
\hline
			& ($\micron$) & (km s$^{-1}$) & (erg s$^{-1}$ cm$^{-2}$) & ($\micron$) & (km s$^{-1}$) & (erg s$^{-1}$ cm$^{-2}$) \\
\hline 

ISO-Oph 150   	&	2.1659	 &	+44	 	 &	5.22E-15	&	--		&	--	&	--		\\
J162145.1	  	&	2.1661	 &	+80	 	 &	3.41E-14	&	1.2822	&	+89	&	8.37E-15	\\
J164526.7	  	&	2.1694	 &	+538 	 &	4.38E-14	&	1.2826	&	+196	&	3.07E-15	\\
Oph-emb 18   	&	2.1661     &	+80	 	 &	1.67E-14	&	--		&	--	&	--		\\
J162748.2	 	&	2.1661	 &	+80	 	 &	2.39E-14	&	--		&	--	&	--		\\
Oph-emb 9  	&	2.1661	 &	+80	 	 &	5.89E-14	&	--		&	--	&	--		\\
Oph-emb 22   	&	2.1661	 & 	+80	 	 &	1.18E-13	&	--		&	--	&	--		\\
Oph-emb 7   	&	2.1664     &	+115	 	 &	3.67E-15	&	--		&	--	&	--		\\
J162138.7	   	&	2.1587	 &	-941  	 &	3.31E-18	&	--		&	--	&	--		\\

\hline
\end{tabular}
\begin{tablenotes}
\item[a] The line centre wavelength.
\item[b] The line centre velocity. The uncertainty on the velocity measurement is $\sim$20 per cent. 
\item[c] The error on flux measurements is 20-30 per cent.
\end{tablenotes}
\end{threeparttable}
\end{table*}

 \begin{figure*}
  \centering              
     \includegraphics[width=3.3in]{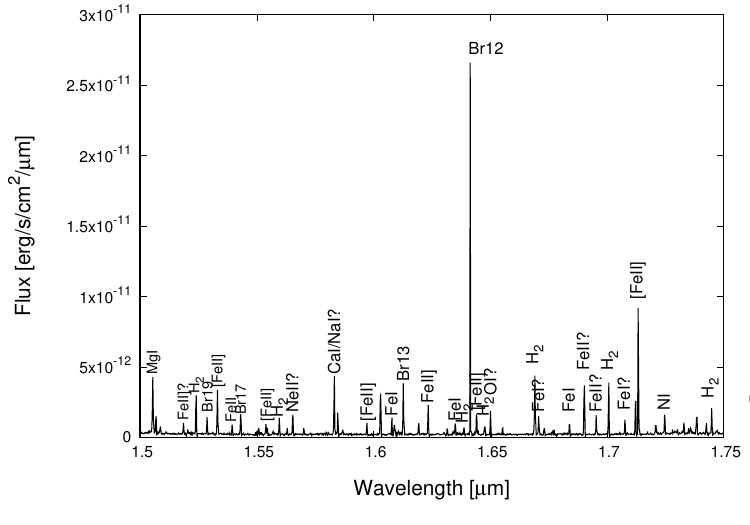}
     \includegraphics[width=3.3in]{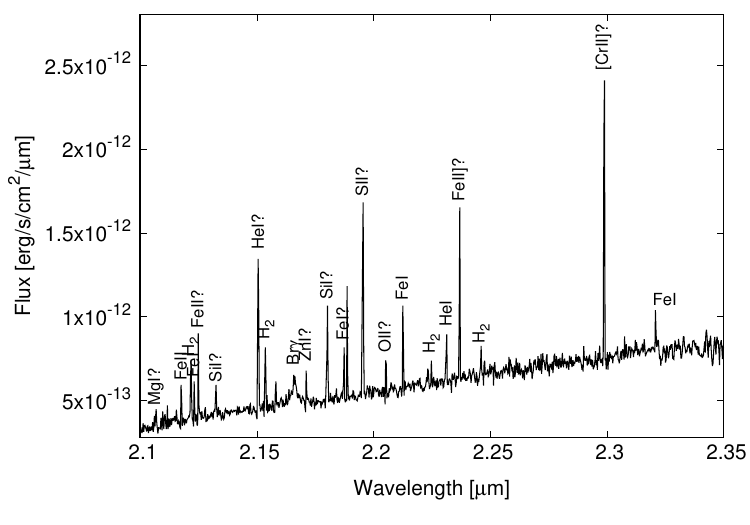}	
      \caption{The H and K$_{\rm s}$ spectra for ISO-Oph 150.  }
     \label{spec-targ9}
  \end{figure*}    
  
 \begin{figure*}
  \centering           
     \includegraphics[width=3.3in]{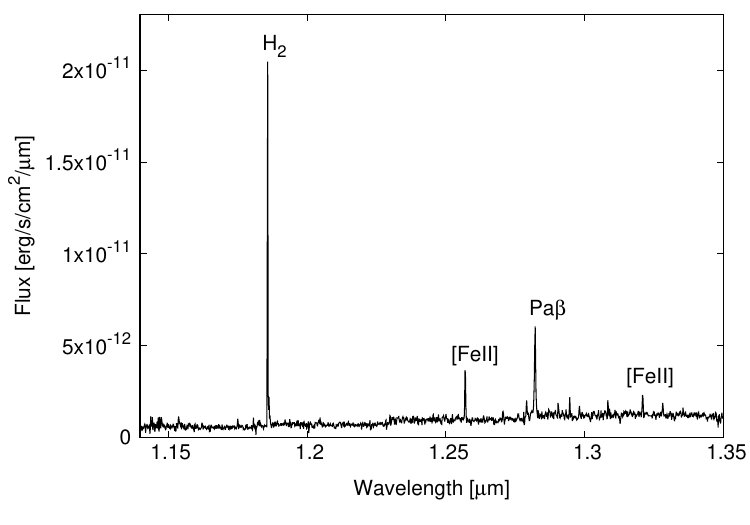}
     \includegraphics[width=3.3in]{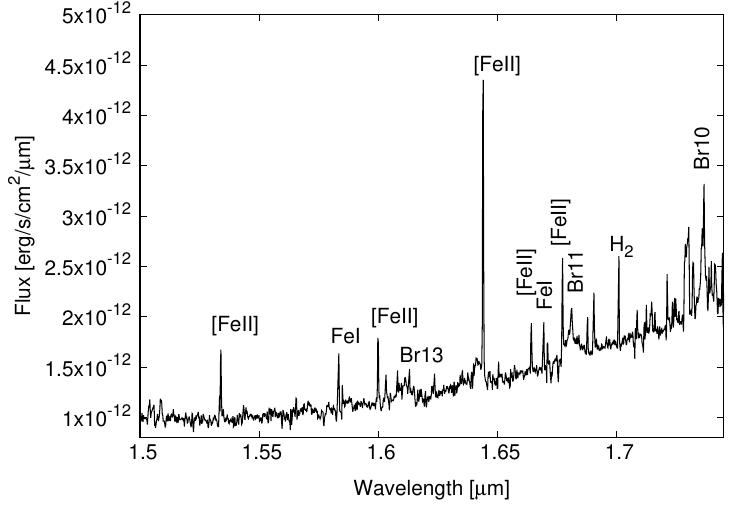} 
     \includegraphics[width=3.3in]{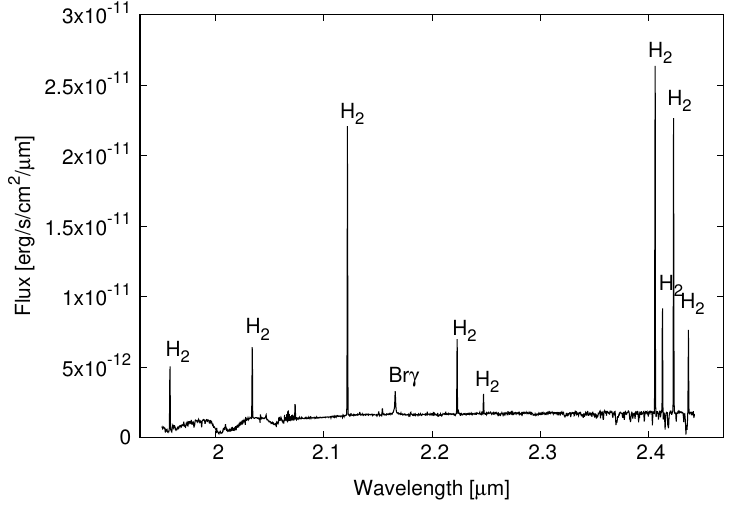}	
      \caption{The J, H, and K$_{\rm s}$ spectra for J162145.1.  }
     \label{spec-pBD7}
  \end{figure*}       

 \begin{figure*}
  \centering 
     \includegraphics[width=3.3in]{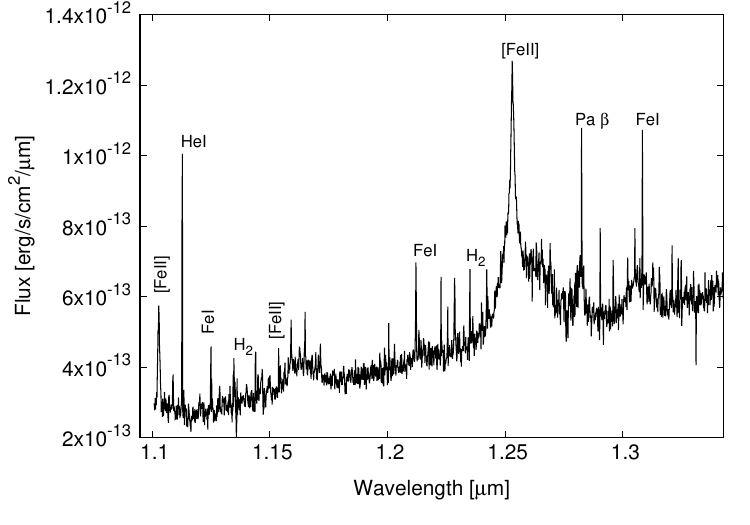}
     \includegraphics[width=3.3in]{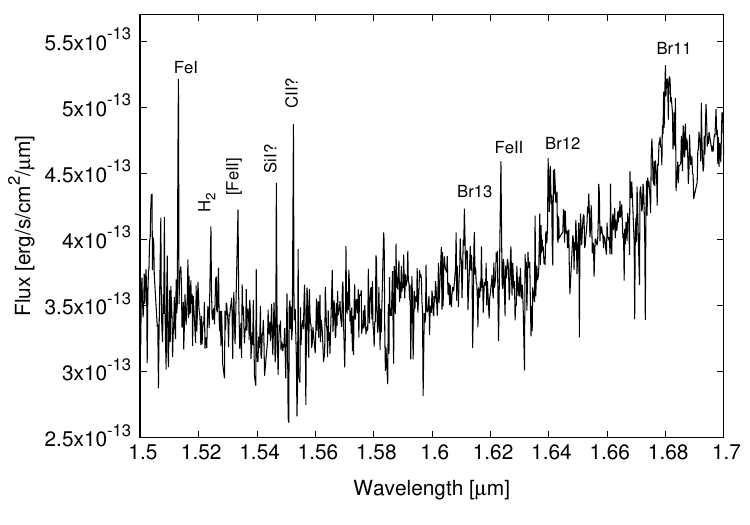}
     \includegraphics[width=3.3in]{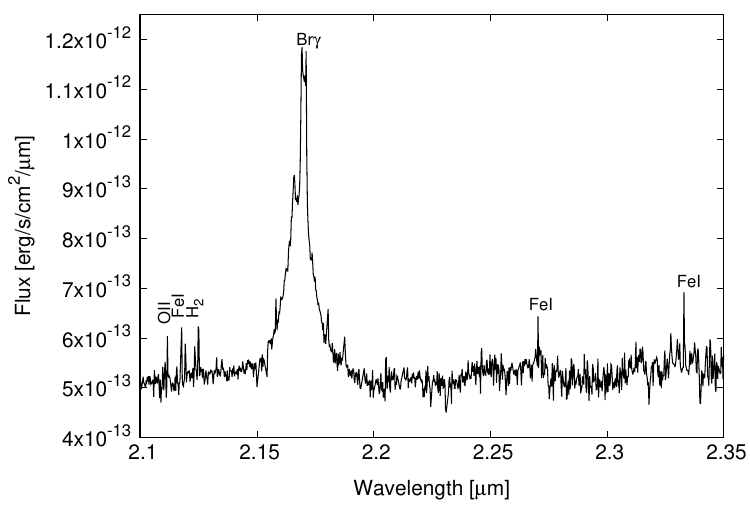} 	
      \caption{The J, H, and K$_{\rm s}$ spectra for J164526.7. }
     \label{spec-targ11}
  \end{figure*}

   \begin{figure*}
  \centering 
     \includegraphics[width=3.3in]{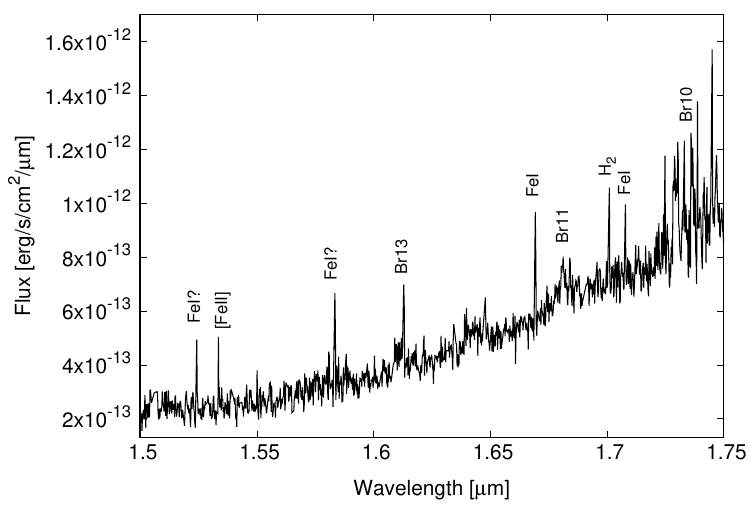}      
     \includegraphics[width=3.3in]{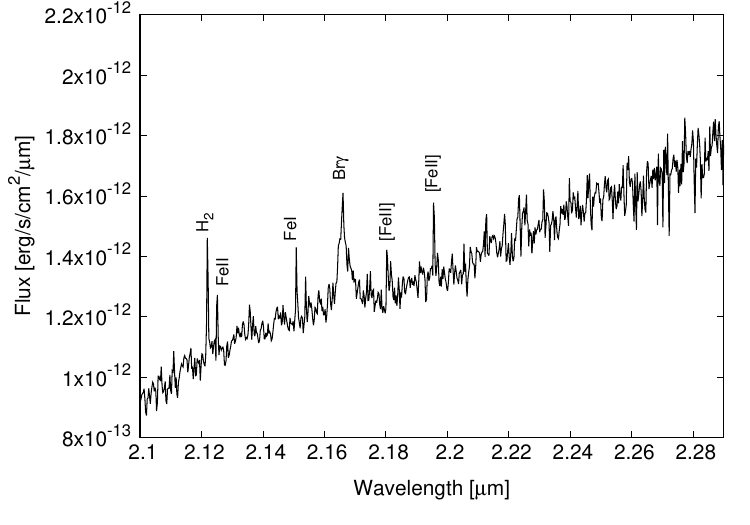}                           
      \caption{The H and K$_{\rm s}$ spectra for Oph-emb 18.  }
     \label{spec-targ3}
  \end{figure*}

   \begin{figure*}
  \centering 
     \includegraphics[width=3.3in]{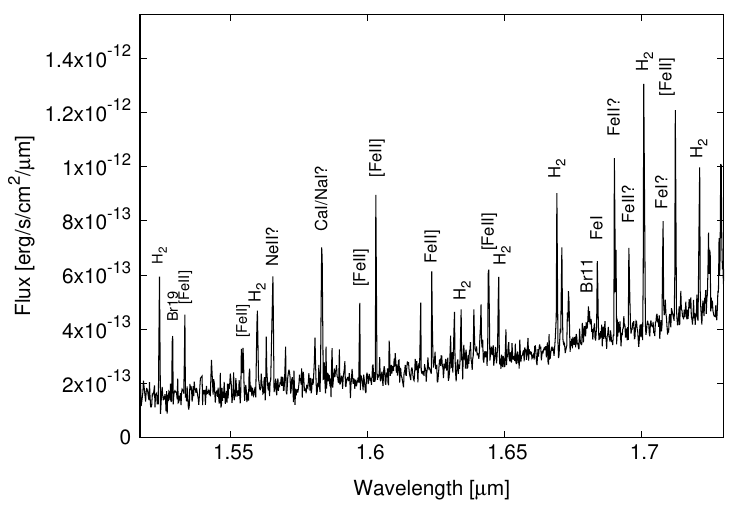}                
     \includegraphics[width=3.3in]{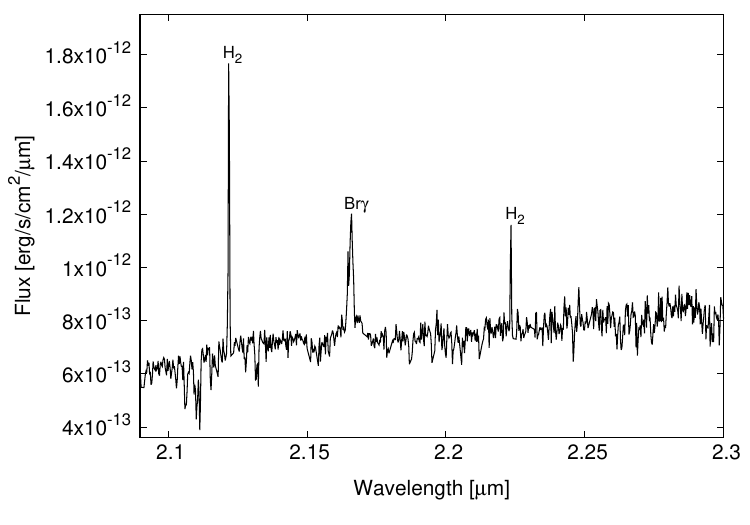}  
      \caption{The H and K$_{\rm s}$ spectra for  J162748.2. }
     \label{spec-targ10}
  \end{figure*}

   \begin{figure*}
  \centering 
     \includegraphics[width=3.3in]{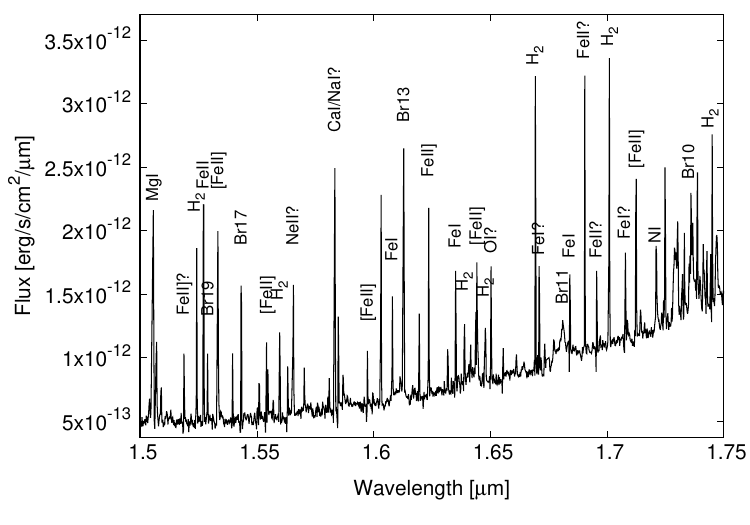}      
     \includegraphics[width=3.3in]{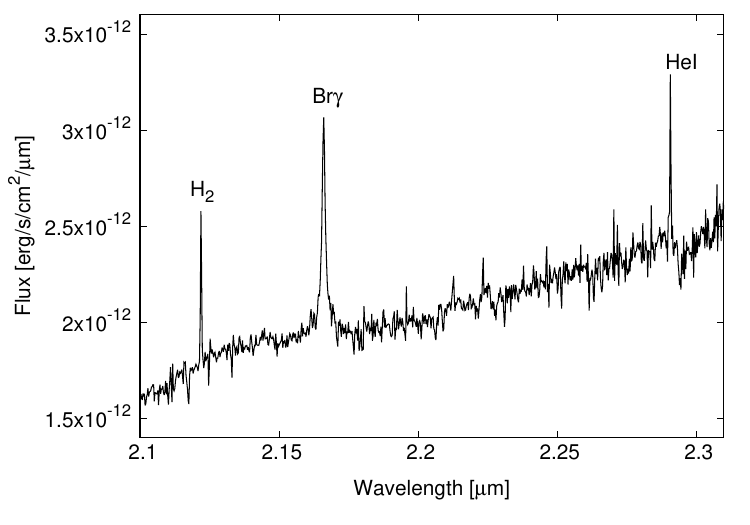}     
      \caption{The H and K$_{\rm s}$ spectra for Oph-emb 9.  }
     \label{spec-targ5}
  \end{figure*}

   \begin{figure*}
  \centering 
     \includegraphics[width=3.3in]{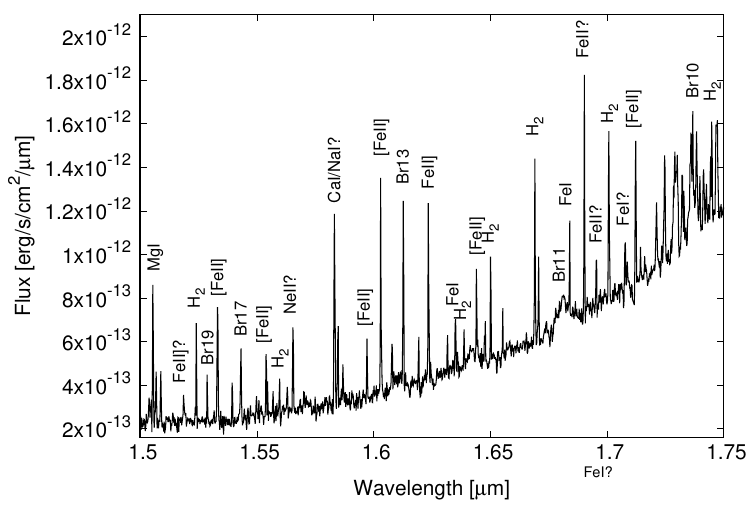} 
     \includegraphics[width=3.3in]{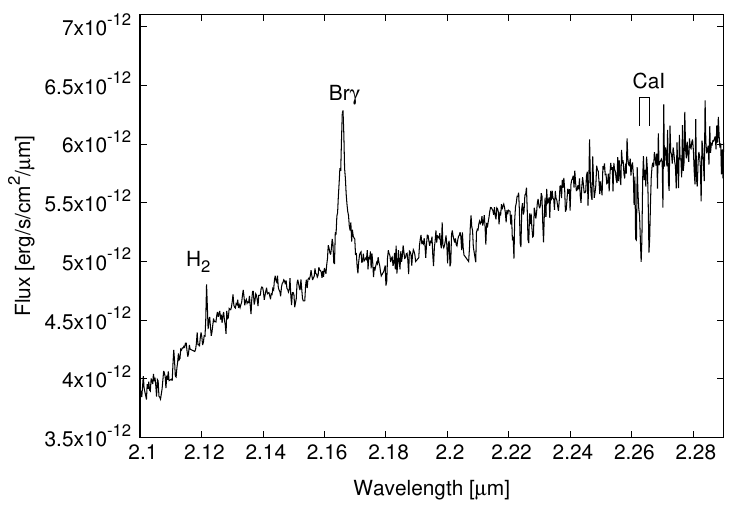}   
      \caption{The H and K$_{\rm s}$ spectra for Oph-emb 22.  }
     \label{spec-targ4}
  \end{figure*}

   \begin{figure*}
  \centering 
     \includegraphics[width=3.3in]{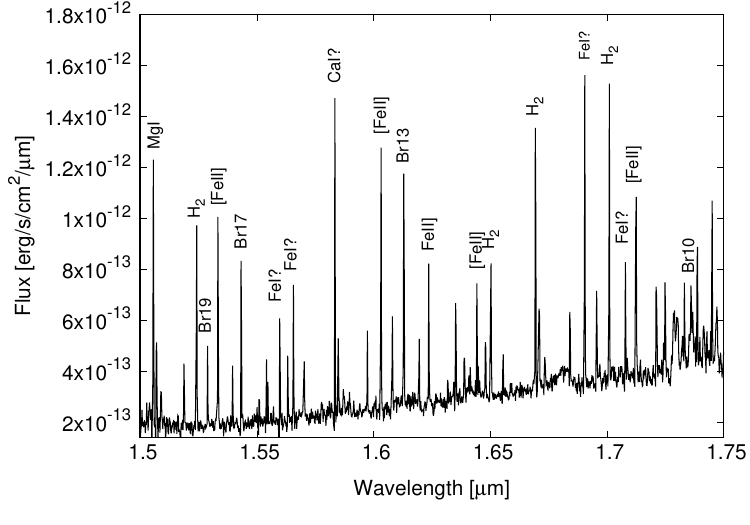}                
     \includegraphics[width=3.3in]{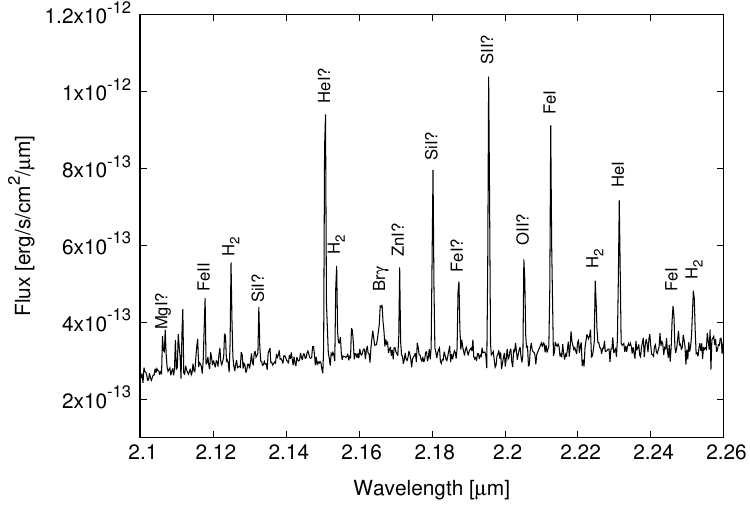} 
      \caption{The H and K$_{\rm s}$ spectra for Oph-emb 7.  }
     \label{spec-targ1}
  \end{figure*}

   \begin{figure*}
  \centering 
     \includegraphics[width=3.3in]{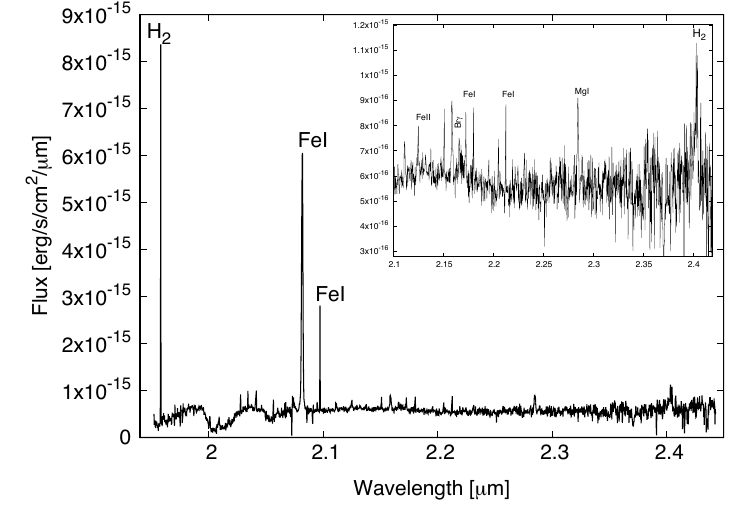}                                                              
      \caption{The K$_{\rm s}$ spectrum for J162138.7. }
     \label{spec-targ6}
  \end{figure*}

\bsp	
\label{lastpage}
\end{document}